\documentclass[lettersize,journal,onecolumn]{IEEEtran}
\usepackage{amsmath,amsfonts}
\usepackage{algorithmic}
\usepackage{algorithm}
\usepackage{array}
\usepackage{textcomp}
\usepackage{stfloats}
	\usepackage{url}
\usepackage{verbatim}
\usepackage{graphicx}
\usepackage{subcaption}
\usepackage{cite}
\usepackage{color}
\usepackage{colortbl}
\usepackage{enumitem}
\setlist[enumerate]{before=\setlength{\emergencystretch}{6em}}

\newtheorem{lemma}{Lemma}
\newtheorem{spacingcountsrestated}{Lemma}

\newtheorem{theorem}{Theorem}

\newtheorem{proposition}{Proposition}

\newtheorem{claim}{Claim}
\newtheorem{assertion}{Assertion}

\newenvironment{proof}{
	\vspace{1ex}
	{\noindent\bf Proof:}}{\eop\vspace{1ex}}
\newcommand{\eop}{\hspace*{\fill}\mbox{$\Box$}}     % End of proof

\newcommand{\pll}{\kern 0.40em/\kern -0.82em /\kern 0.40em}

\newcommand{\Len}{\mathrm{Len}}

\usepackage{placeins}
\begin{document}

\title{Asymptotic Critical Transmission Radii in 1D Spatial Vehicular Ad Hoc Networks}
%\title{Asymptotic Critical Transmission Radii for Vehicular Ad Hoc Networks on Spatial Curves}

\author{Jie Ding,
	Xiang Wei,
%    Yong Li, 
	Shuai Ma,
	and Xiaohua Xu
	
	\IEEEcompsocitemizethanks{
		\IEEEcompsocthanksitem J. Ding  is with the School of Computer Science, Jiangsu University of Science and Technology, Zhenjiang 212100, China.		\protect\\
		E-mail: jieding@just.edu.cn  
		
		\IEEEcompsocthanksitem  X. Wei  is with the School of Computer Science, Jiangsu University of Science and Technology, Zhenjiang 212100, China. 		 \protect\\
		E-mail: 241210702121@stu.just.edu.cn
		
%		\IEEEcompsocthanksitem  Y. Li is with School of Economics, Renmin University of China, Beijing 100872, China. 		 \protect\\
%		E-mail: gibbsli@163.com				
		
		\IEEEcompsocthanksitem  S. Ma  is with SKLSDE Lab, Beihang University, Beijing 100191, China.\protect\\
         E-mail: mashuai@buaa.edu.cn   

        \IEEEcompsocthanksitem  X. Xu  is with the School of Information Engineering,
    	Yangzhou University, Yangzhou 225009, China. 		\protect\\
        E-mail:  xhxu@yzu.edu.cn 
	}
}

% The paper headers
%\markboth{IEEE/ACM Transactions on Networking,~Vol.~X, No.~X, July 2026}%
\markboth{ }%
{\MakeLowercase{\textit{Ding et al.}}: Asymptotic Critical Transmission Radii in Spatial Vehicular Ad Hoc Networks}

%\IEEEpubid{0000--0000/00\$00.00~\copyright~2021 IEEE}
% Remember, if you use this you must call \IEEEpubidadjcol in the second
% column for its text to clear the IEEEpubid mark.

\maketitle

\begin{abstract}
This paper investigates the transmission radii required for local neighbor
availability and global connectivity in vehicular ad hoc networks (VANETs)
with $n$ vehicles independently and uniformly distributed along roads in
three-dimensional space. We model each road as a one-dimensional curve
and join two vehicles when their Euclidean distance is at most the
transmission radius.
For each fixed nonnegative integer $k$, we derive the limiting distributions
of the critical radii for minimum degree at least $k+1$ and for
$(k+1)$-vertex connectivity in the resulting random geometric graph.
For roads of unit length, the respective leading terms are $\frac{\log n}{2n}$
and $\frac{\log n}{n}$. The lower-order terms for vertex connectivity depend on
whether the road is closed. For closed roads, the limit under the natural
spacing normalization also depends on the parity of $k$.
The results cover smooth roads and piecewise smooth roads with finitely
many corners under suitable regularity conditions.
Monte Carlo simulations on five road geometries compare the ideal geometric
model with a channel model incorporating path loss, shadowing, and
Nakagami-$m$ fading. The reference radius sets the connection distance in
the ideal model and the distance at which mean received power equals receiver
sensitivity in the channel model.
For each geometry and $k$ tested, the simulated channel attains a given
vertex-connectivity probability at a smaller reference radius than the ideal
model, but requires a larger reference radius for a given minimum-degree
probability.
\end{abstract}

\begin{IEEEkeywords}
Vehicular ad hoc networks, random geometric graph, critical transmission radius, one-dimensional spatial curve
\end{IEEEkeywords}

\section{Introduction and main results}\label{sec-intro}

Vehicular ad hoc networks (VANETs) are a key component of the Internet of Things (IoT) in intelligent transportation systems (ITS). Their applications continue to expand with advances in autonomous driving, smart cities, and digital twins~\cite{Saoud2024,Albinhamad2025}. VANETs use vehicles as mobile network nodes and enable information exchange via vehicle-to-vehicle (V2V) and vehicle-to-infrastructure (V2I) communications over wireless technologies such as WLAN and cellular networks~\cite{Shrestha2020}. Existing studies indicate that, compared with infrastructure-dependent V2I communication, direct V2V communication often offers advantages in terms of message propagation efficiency and coverage~\cite{Paridel2014,Dai2018,Naskath2021}. Traditionally, VANETs have primarily been used for the real-time dissemination of accident warnings, safety notifications, and road and weather information to enhance road safety and traffic efficiency~\cite{Muhammed2011,Chandrasekharamenon2012}. In such applications, delays or losses in information transmission can threaten not only traffic efficiency but also operational safety. VANETs also support in-vehicle infotainment services~\cite{yan2011} (e.g., streaming audio or video and running real-time interactive applications), thereby improving the user experience of drivers and passengers.

The role of VANETs is also expanding from post-event warnings to real-time cooperative control. Their applications now include multi-source sensor data fusion among vehicles for cooperative perception~\cite{zhang2025vehicle,zhao2025safety}, as well as cooperative decision-making, platoon control, and traffic optimization within integrated vehicle--road--cloud frameworks~\cite{gao2024vehicle,sanchez2024distributed}. These distributed intelligent systems depend on reliable end-to-end communication. Unlike traditional cellular networks with relatively stable topologies, VANETs have highly dynamic and unpredictable topologies because of vehicle mobility and random wireless channel conditions~\cite{Fernandez2011}. Characterizing connectivity in large-scale VANETs and evaluating resilience to topology changes and random failures are therefore important for these applications.

\begin{figure}[ht]
	\centering
	\includegraphics[width=0.60\linewidth]{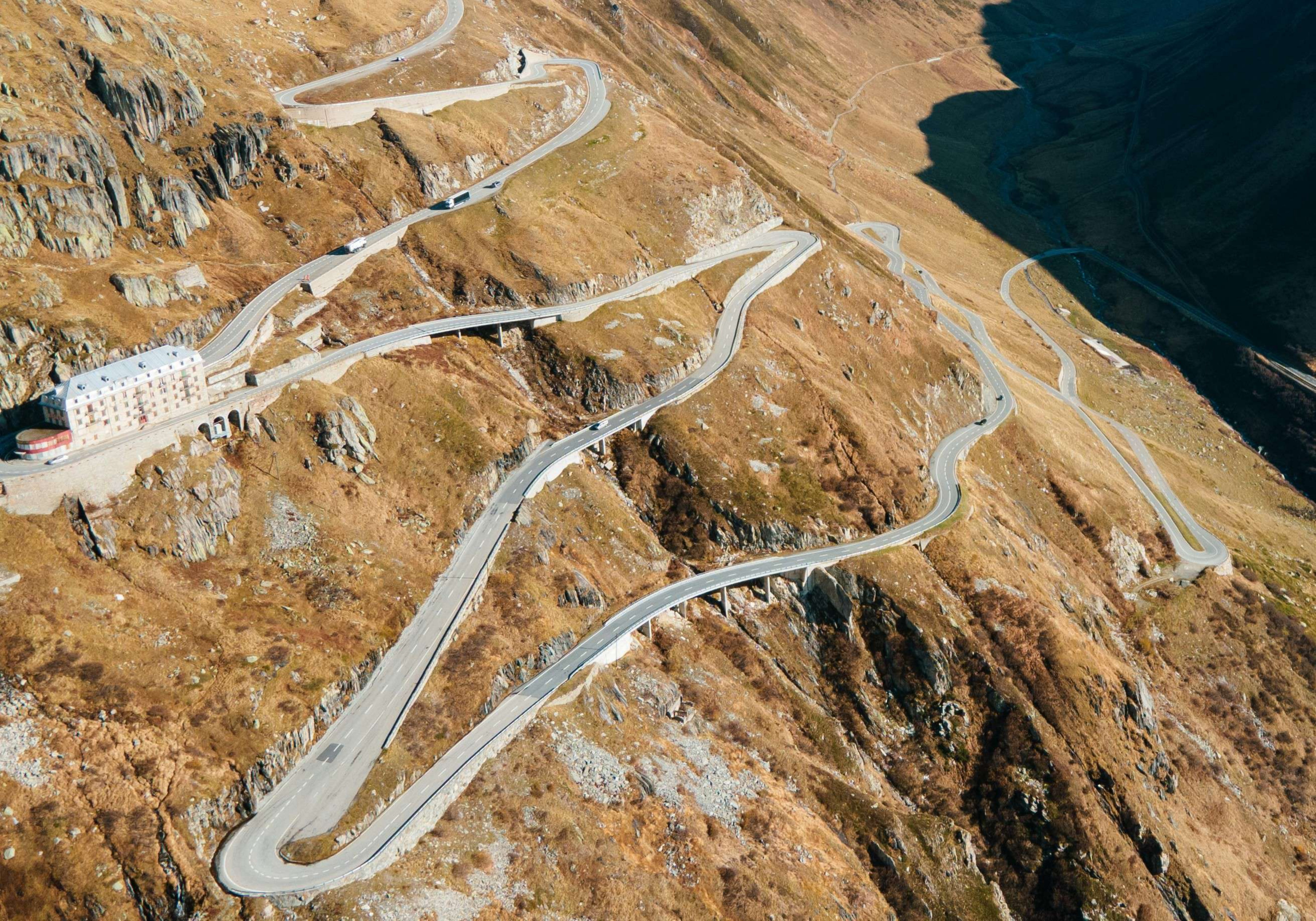}
	\caption{The winding Furka Pass road descending into Gletsch, Switzerland. (Source: \cite{unsplash_furka})}
	\label{fig:scene}
\end{figure}

This paper focuses on V2V communication along roads that may follow curved paths in three-dimensional space, as illustrated in Fig.~\ref{fig:scene}. Let $\mathbf{u}: I \rightarrow \mathbb{R}^3$ denote a road centerline represented by a curve in three-dimensional Euclidean space, expressed as $\mathbf{u}(\tau) = (\alpha(\tau), \beta(\tau), \gamma(\tau))$ for $\tau \in I$, where $I \subset \mathbb{R}$ is an interval. Let $\Omega = \{ \mathbf{u}(\tau): \tau \in I \}$. The curve is parameterized by its arc length $\tau$ and is taken to be of unit length, i.e., $I = [0,1]$. For a non-closed curve, its boundary consists of the endpoints, so $\partial\Omega = \{\mathbf{u}(0), \mathbf{u}(1)\}$. For a closed curve (e.g., a circle), $\mathbf{u}(0) = \mathbf{u}(1)$ and $\partial\Omega = \emptyset$.
The underlying topology of such a VANET can be naturally described by a random
geometric graph~\cite{Ding2025-IEEETON, Badiu2023, PJWan-IT-asymptotic-radius,
Haenggi-book2012, Penrose-RGG-book}. Vehicles or communication devices deployed
along the road centerline are modeled as vertices of the graph, represented by a
binomial point process $\chi_n$ consisting of $n$ independent points
sampled uniformly with respect to arc length on the spatial curve
$\Omega\subset\mathbb{R}^3$. Assuming that all devices employ the same
transmission range $r_n$, an undirected communication link is established
between two devices whenever their Euclidean distance is no larger than
$r_n$. The collection of such links forms the edge set, and the resulting
random geometric graph is denoted by $G(\chi_n,r_n)$. 

This curve-supported random geometric graph framework is not limited to VANETs.
It also provides a useful abstraction for a broad class of networks whose nodes
are deployed along essentially one-dimensional infrastructures or trajectories.
Typical examples include wireless sensor networks deployed along oil, gas, or
water pipelines; monitoring and communication systems along railway lines, bridges,
and long-span tunnels; underground sensor networks in mine galleries; and
autonomous unmanned aerial vehicles or robotic formations moving along prescribed continuous paths.
In all these scenarios, the nodes are spatially constrained by an underlying
curve-like structure, while reliable operation depends critically on local
neighbor availability and global graph connectivity. Therefore, a rigorous characterization of the critical transmission radius for random geometric graphs supported on spatial curves is of fundamental relevance not only to VANET connectivity analysis, but also to the design of reliable communication mechanisms for a wide range of networks deployed along curves.

%Connectivity is a key topological property of graphs and is fundamental to building robust network communications. Specifically, a graph is said to be $k$-connected if it remains connected after the removal of any set of at most $k-1$ vertices. The connectivity $\kappa$ of a graph is the largest integer $k$ for which the graph is $k$-connected. In the random geometric graph model $G(\chi_n, r_n)$, two core thresholds are typically of interest, as they directly govern fundamental network capabilities. The first is the minimum radius required for the graph to become $k$-connected, denoted by $\rho(\chi_n; \kappa \geq k)$, which quantifies the network's resilience to node failures. The second is the minimum radius required for the graph to have a minimum vertex degree $\delta$ of at least $k$, denoted by $\rho(\chi_n; \delta \geq k)$, which is a prerequisite for basic network operation and a necessary (though not sufficient) condition for higher connectivity. As noted in~\cite{Ding2025-IEEETON}, various performance metrics---such as coverage, throughput and routing efficiency---depend critically on these two transmission radii.

In the random geometric graph model $G(\chi_n,r_n)$, two connectivity-related
properties are of central interest, since they characterize different aspects
of network reliability. The first is vertex connectivity. A graph is said
to be $k$-connected if it remains connected after the removal of any set of
fewer than $k$ vertices, and its connectivity $\kappa$ is the largest
integer $k$ for which this property holds. This quantity captures the global
connectivity and fault tolerance of the network. We denote by
$\rho(\chi_n;\kappa\geq k)$ the minimum transmission radius required for
$G(\chi_n,r_n)$ to be $k$-connected. The second is the minimum vertex degree $\delta$, which describes local neighbor availability. The condition $\delta\geq k$ means that every vertex has at least $k$ neighbors. We denote by $\rho(\chi_n;\delta\geq k)$ the minimum transmission radius required for the minimum degree to be at least $k$. Since $k$-connectivity implies $\delta\geq k$, the minimum-degree condition is a necessary, though not sufficient, condition for $k$-connectivity. It is also a basic requirement for reliable network operation. Many studies have analyzed the connectivity of one-dimensional random geometric graphs~\cite{yan2011,han2007very,han2009,han2012,appel2002connectivity,zhao2015absence}. Among them, Yan \emph{et al.}~\cite{yan2011} derived necessary and sufficient conditions for $k$-connectivity in one-dimensional linear vehicular ad hoc networks and provided an analytical expression for the $k$-connectivity probability based on matrix decomposition. Regarding the limiting behavior of connectivity, Han \emph{et al.}~\cite{han2007very} first proved a strong zero-one law for connectivity under a uniform distribution using the first- and second-moment methods; they then extended this result to non-uniform distributions in~\cite{han2009}, obtaining a strong zero-one law and critical scaling under the assumptions of non-zero density and weak continuity. Under strictly positive density, they further established the density condition and critical threshold for a ``very strong'' zero-one law of connectivity using the same approach~\cite{han2012}. Appel \emph{et al.}~\cite{appel2002connectivity} gave the threshold for connectivity in one-dimensional random geometric graphs as $\frac{\log n}{n}$. Zhao \emph{et al.}~\cite{zhao2015absence} proved that the threshold for the absence of isolated vertices in one-dimensional geometric random graphs is $\frac{\log n}{2n}$, i.e., half of the connectivity threshold.

However, existing one-dimensional results are primarily concerned with $1$-connectivity or the absence of isolated vertices. Research on $k$-connectivity and the condition that the minimum vertex degree is at least $k$ in random geometric graphs has mainly focused on two or more dimensions. For instance, Penrose~\cite{Penrose-k-connectivity,Penrose-RGG-book} developed a unified framework for characterizing the critical radii associated with $k$-connectivity and minimum-degree conditions. Building upon this framework, Wan \emph{et al.}~\cite{PJWan-IT-asymptotic-radius,PWan04:Asymptotic-critical-transmission-MobileHoc} gave explicit forms of the critical radii $\rho(\chi_n;\delta\geq k+1)$ and $\rho(\chi_n;\kappa\geq k+1)$ in the unit square and the unit disk. These results were subsequently unified and extended to arbitrary convex regions of unit area in the following theorem~\cite{Ding2025-IEEETON}:
\renewcommand*{\thetheorem}{\Alph{theorem}}
\begin{theorem}\label{thm:combined-Main}(\cite{Ding2025-IEEETON,Ding2018-2DRadii})
	Let $\Omega\subset \mathbb{R}^2$ be a convex region of unit area with
	boundary length $\mathrm{Len}(\partial\Omega)$. Let $k\geq 0$ be an integer
	and let $c>0$ be a constant.
	\par (i) If $k>0$, let
	\begin{equation*}
		r_n=\sqrt{\frac{\log n+(2k-1)\log\log n+\xi}{\pi n }},
	\end{equation*}
	where $\xi$ satisfies
	$$ \setlength{\arraycolsep}{1pt}\left\{\begin{array}{cc}
		\xi=-2\log\!\left(\sqrt{e^{-c}+\frac{\pi (\mathrm{Len}(\partial\Omega))^2}{64}}-\frac{\mathrm{Len}(\partial\Omega)\sqrt{\pi}}{8}\right), & k=1, \\
		\xi=2\log \left(\frac{\mathrm{Len}(\partial\Omega)\sqrt{\pi}}{2^{k+1}k!}\right)+2c, & k>1. \\
	\end{array}
	\right.
	$$
	\par (ii) If $k=0$, let $r_n=\sqrt{\frac{\log n+c}{\pi n }}.$
	
	Then  the probabilities of the two events
	$\rho(\chi_n;\delta\geq k+1)\leq r_n$ and $\rho(\chi_n;\kappa\geq
	k+1)\leq r_n$  converge to $\exp\left(-e^{-c}\right)$  as $n\rightarrow\infty$.
\end{theorem}

Ding \emph{et al.}~\cite{ding2025asymptotic} further studied a simply connected compact region in $\mathbb{R}^3$ and obtained the exact asymptotic distributions of $\rho(\chi_n;\delta\geq k+1)$ and $\rho(\chi_n;\kappa\geq k+1)$. Their results are as follows:
\begin{theorem}\label{thm:Main3D}(\cite{ding2025asymptotic})
	Suppose $\Omega\subset \mathbb{R}^3$ is a simply connected compact region of unit volume. The point process $\chi_n$ is  uniformly distributed on $\Omega$.
	The boundary $\partial\Omega$ of the region has finite area $\mathrm{Area}(\partial\Omega)$ and
	satisfies  one of the following conditions:
	\begin{enumerate}[label=(\roman*)]
		\item The boundary $\partial\Omega$ is $C^2$-smooth everywhere.
		\item The boundary $\partial\Omega$ is piecewise $C^2$-smooth, and the non-smooth points lie on  a curve $\sigma$ of finite length and zero area.
		The maximum and minimum principal curvatures of the surface  $\partial\Omega\backslash \sigma$  are uniformly bounded.
		In addition, $\liminf_{r\rightarrow 0} \inf_{x\in\Omega}\frac{|B(x,r)\cap \Omega |}{|B(x,r)|}>\frac{1}{4}.$
		\item The boundary $\partial\Omega$ is $C^2$-smooth everywhere except for a finite number of points $\{A_i\}_{i=1}^M$.
		The maximum and minimum principal curvatures of the surface  $\partial\Omega\backslash \{A_i\}_{i=1}^M$  are uniformly bounded.
		Additionally, the region satisfies $\liminf_{r\rightarrow 0} \inf_{x\in\Omega}\frac{|B(x,r)\cap \Omega|}{|B(x,r)|}>0.$
	\end{enumerate}
	Assume $k\geq 0$ is an integer and $c>0$ is a constant.
	Let
	\begin{equation*}
		r_n= \left(\frac{\log n+(\frac{3k}{2}-1)\log\log n+\xi}{  \pi n  }\right)^{\frac{1}{3}},
	\end{equation*}
	where $\xi$ satisfies
	\begin{equation*}
		\mathrm{Area}(\partial\Omega)\frac{e^{-\frac{2\xi}{3}}}{ \pi^{\frac{1}{3}}} \left(\frac{2}{3}\right)^k\frac{1}{k!} =e^{-c}.
	\end{equation*}
	Then the probabilities of the two events
	$\rho(\chi_n;\delta\geq k+1)\leq r_n$ and
	$\rho(\chi_n;\kappa\geq k+1)\leq r_n$ converge to
	$\exp\left(-e^{-c}\right)$ as $n\rightarrow\infty$.
\end{theorem}

The above theorem provides an asymptotic critical transmission radius for three-dimensional space, which is of order $\Theta\bigl((\frac{\log n}{n})^{\frac{1}{3}}\bigr)$. However, this result is derived under the assumption that nodes are distributed within a three-dimensional region and is not directly applicable to nodes constrained to lie on a spatial curve in $\mathbb{R}^3$. Applying this three-dimensional critical radius directly in such scenarios would lead to unnecessary transmit power consumption.

{For random geometric graphs on curves in $\mathbb R^3$, we derive
the limiting distributions of the critical radii for minimum degree
and vertex connectivity. Both radii are of order
$\Theta(\frac{\log n}{n})$, compared with
$\Theta((\frac{\log n}{n})^{\frac{1}{3}})$ in three-dimensional regions.
Theorem~\ref{thm:Main1D} evaluates the two probabilities at $r_n$
and $R_{n,c}$, respectively. The leading term of $R_{n,c}$ is twice
that of $r_n$, although $R_{n,c}=2r_n$ need not hold on a closed curve.}

For the spatial curves studied in this paper, the term ``non-smooth point''
refers exclusively to a corner, where the two outward one-sided unit
tangent directions exist and are distinct. This terminology is used
throughout the analysis below.

The proof treats minimum degree and vertex connectivity separately.
For minimum degree, we estimate local neighborhood lengths and apply
Poisson approximation to low-degree vertex counts, followed by
de-Poissonization, with endpoints and non-smooth points handled separately.
For vertex connectivity, arc-length parametrization leads to different
spacing criteria on an interval and a circle: one sufficiently long gap
disconnects an interval graph, whereas two are required on a circle.
We analyze the gaps that can arise after deleting at most $k$ vertices,
using Holst's extreme-spacing theorem~\cite{holst1980multiple} and
additional exceedance-count estimates. Chord--arc comparisons and
localization away from non-smooth points then transfer the resulting
connectivity limits to the Euclidean graphs on the original curves.

For convenience, we define the following auxiliary function for the
Poisson point process considered in Section~\ref{sec:Pro-2}:
\begin{equation*}
	\psi^k_{n,r}(x)= \frac{\left(n|B(x,r)\cap\Omega|\right)^k
		e^{-n|B(x,r)\cap\Omega|}}{k!},
\end{equation*}
where $|B(x,r)\cap\Omega|=\operatorname{Len}\bigl(B(x,r)\cap\Omega\bigr)$
denotes the arc length of the intersection. The function $\psi^k_{n,r}(x)$
is the probability that a vertex inserted at $x$ has degree $k$ in the
geometric graph with radius $r$ on a Poisson point process of intensity
$n$ with respect to arc-length measure.

Our main result is as follows:
\renewcommand*{\thetheorem}{\arabic{theorem}}
\setcounter{theorem}{0}
\begin{theorem}\label{thm:Main1D}
	Suppose $\Omega\subset\mathbb{R}^3$ is a closed or non-closed curve of
	unit length, parameterized by arc length. Assume that $\Omega$ has no
	self-intersections, except for the identification of the two endpoints
	in the closed case, and satisfies one of the following conditions:
	\begin{enumerate}[label=(\roman*)]
		\item The curve is $C^2$-smooth everywhere, with uniformly bounded
		curvature.
        \item The curve is $C^2$-smooth except at finitely many non-smooth
        points, as defined above. On each smooth branch, its curvature
        is uniformly bounded.
	\end{enumerate}
	Let $k$ be a fixed nonnegative integer and let $c\in\mathbb R$ be fixed. Define
	\begin{equation}\label{eq:Theorem-radius}
		r_{n,c} :=
		\frac{\log n+k\log\log n+c-\log(k!)}{2n},
	\end{equation}
	which we denote by $r_n$ for simplicity.
	Let $p=\lfloor \frac{k}{2}\rfloor$, and let $\lambda_c>0$ be the
	unique solution of
	\begin{equation}\label{eq:lambda-c}
		\lambda_c-\log(1+\lambda_c)=e^{-c}.
	\end{equation}
	Define
	\begin{equation}\label{eq:connectivity-shift}
		d_k(c) :=
		\begin{cases}
			-\log\lambda_c, & k \text{ even},\\[1mm]
			c,             & k \text{ odd}.
		\end{cases}
	\end{equation}
	and set
	\begin{equation}\label{eq:connectivity-radius}
		\begin{aligned}
			R_{n,c}:=\begin{cases}
			2r_n, & \Omega\text{ non-closed},\\[2mm]
			\displaystyle
			\frac{\log n+p\log\log n+d_k(c)-\log(p!)}{n},
			&\Omega\text{ closed}.
		\end{cases}
\end{aligned}
	\end{equation}
	Then, 
	\[
		\lim_{n\to\infty} n\int_\Omega \psi^k_{n,r_n}(x)\,\mathrm{d}s
		= e^{-c},
	\]
	and
	\begin{equation*}
		\begin{aligned}
			\lim_{n\to\infty}\Pr\{\rho(\chi_n;\delta\geq k+1)\leq r_n\}
			=\lim_{n\to\infty}\Pr\{\rho(\chi_n;\kappa\geq k+1)\leq R_{n,c}\}
			=\exp(-e^{-c}).
		\end{aligned}
	\end{equation*}
\end{theorem}
The solution in \eqref{eq:lambda-c} is well defined because
$x-\log(1+x)$ increases strictly from $0$ to $\infty$ on $(0,\infty)$.
{The leading terms of $r_n$ and $R_{n,c}$ are
$\frac{\log n}{2n}$ and $\frac{\log n}{n}$, respectively. Thus,}
$\frac{R_{n,c}}{r_n}\to2$, although $R_{n,c}=2r_n$ need not hold exactly.

In this paper, $C^2$ smoothness means that the arc-length parametrization of
the curve is twice continuously differentiable, and $\log$ denotes the natural logarithm (i.e., base $e$).
We prove Theorem~\ref{thm:Main1D} through the following three propositions:
\begin{proposition}\label{pro:Explicit-Form}
	Under the assumptions of Theorem~\ref{thm:Main1D},
	\begin{equation*}
{		\lim_{n\rightarrow\infty} \int_{\Omega}n\psi^k_{n,r_n}(x)\mathrm{d}s= e^{-c}.}
	\end{equation*}
\end{proposition}

\begin{proposition}\label{pro:conclusion-1}   Under the assumptions of Theorem~\ref{thm:Main1D},
	\begin{equation*}
		\lim_{n\rightarrow\infty}\Pr\left\{\rho(\chi_n;\delta\geq k+1)\leq r_n\right\} =\exp(-e^{-c}).
	\end{equation*}
\end{proposition}

\begin{proposition}\label{pro:conclusion-2}
	Under the assumptions of Theorem~\ref{thm:Main1D}, with the
	topology-dependent radius $R_{n,c}$ defined in
	\eqref{eq:connectivity-radius},
	\begin{equation*}
		\lim_{n\to\infty}
		\Pr\{\rho(\chi_n;\kappa\geq k+1)\leq R_{n,c}\}
		=\exp(-e^{-c}).
	\end{equation*}
\end{proposition}

Proposition~\ref{pro:Explicit-Form} provides the intensity asymptotics
needed for the minimum-degree analysis. The proof of
Proposition~\ref{pro:conclusion-1} combines these asymptotics with
local-dependence estimates and de-Poissonization, following the
framework of Penrose~\cite{Penrose-k-connectivity,Penrose-RGG-book}.
Proposition~\ref{pro:conclusion-2} establishes the
connectivity limit independently through the spacing criteria for
the interval and circle models and their transfer to Euclidean graphs.
Together, the three propositions establish Theorem~\ref{thm:Main1D}.

We use the following notation.
(1) $B(x,r)$ denotes the closed Euclidean ball of radius $r$ centered at $x$, and $\|\cdot\|$ denotes the Euclidean norm in $\mathbb R^3$.
(2) For a curve or subarc, $\Len(\cdot)$ and $|\cdot|$ denote arc length. We write $\Omega|_{x,y}$ for the subarc joining $x$ and $y$ and $\Len(x,y)=\Len(\Omega|_{x,y})$ for its length. When $\Omega$ is closed, we take the shorter subarc, choosing either one if both have the same length. For non-closed $\Omega$, we write $\Len(x,\partial\Omega)=\min_{z\in\partial\Omega}\Len(x,z)$ for the arc-length distance from $x$ to the nearer endpoint.
(3) For nonnegative functions $f$ and $g$, we write $f(n)=O(g(n))$ if $f(n)\leq Cg(n)$ for some $C>0$ and all sufficiently large $n$, and $f(n)=\Theta(g(n))$ if $c_1g(n)\leq f(n)\leq c_2g(n)$ for some $0<c_1<c_2$ and all sufficiently large $n$. When $g$ is eventually positive, $f(n)=o(g(n))$ and $f(n)\sim g(n)$ mean that $\frac{f(n)}{g(n)}$ tends to $0$ and $1$, respectively.
(4) For a sequence of random variables $\xi_n$ and a nonnegative function $g$, we write $\xi_n=O_p(g(n))$ if, for every $\epsilon>0$, there exists $C>0$ such that $\Pr\{|\xi_n|\leq Cg(n)\}\geq1-\epsilon$ for all sufficiently large $n$.
When $g$ is eventually positive, $\xi_n=o_p(g(n))$ means that $\frac{\xi_n}{g(n)}$ converges to zero in probability.
Table~\ref{tab:main-notation} summarizes the notation used in the main theorem and its proof.
\begin{table}[!t]
\centering
\caption{Principal notation}\label{tab:main-notation}
\small\renewcommand{\arraystretch}{1.12}
\begin{tabular}{@{}p{.31\linewidth}p{.65\linewidth}@{}}
\hline
Notation & Description\\ \hline
$\Omega,\ \mathbf u(\tau)$ & Unit-length road curve and its arc-length parametrization.\\
$\chi_n,\ \mathcal P_n$ & A sample of $n$ independent points uniformly distributed on $\Omega$ with respect to arc length, and a Poisson point process on $\Omega$ with intensity measure $n\,\mathrm ds$, respectively.\\
$B(x,r),\ \|\cdot\|$ & $B(x,r)=\{y\in\mathbb R^3:\|y-x\|\leq r\}$ is the closed Euclidean ball centered at $x$, where $\|\cdot\|$ denotes the Euclidean norm.\\
$\Len(\cdot),\ |\cdot|$ &
Both denote arc length. In particular,
$\Len(x,y)=\Len(\Omega|_{x,y})$ is the arc-length
distance between $x$ and $y$, and
$\Len(x,\partial\Omega)$ is the arc-length distance
to the nearer endpoint, if applicable.\\
$G_n(r)=G(\chi_n,r),\ H_n(r)$ & Graphs with connection radius $r$ under Euclidean and intrinsic distance, respectively.\\
$\delta(G),\ \kappa(G)$ & Minimum degree and vertex connectivity of $G$.\\
$\rho(\chi_n;\delta\geq k+1)$, $\rho(\chi_n;\kappa\geq k+1)$ & Smallest radii at which the graph on $\chi_n$ has minimum degree or vertex connectivity at least $k+1$, respectively.\\
$r_{n,c}=r_n,\ R_{n,c}$ & {Deterministic radii} for minimum degree and vertex connectivity in~\eqref{eq:Theorem-radius} and~\eqref{eq:connectivity-radius}.\\
$\psi^k_{n,r}(x),\ W'_{k,n}(r)$ & Probability that a point inserted at $x$ has degree $k$, and number of degree-$k$ vertices in the original Poisson graph.\\
$D_i,\ \Delta_i$ & Elementary interval and circular spacings, respectively. Circular indices are interpreted cyclically.\\
$N_n^{(k+1)},\ \widetilde M_n^{(k+1)},\ M_n^{(q)}$ & Maximum spacing of order $k+1$ between sample points on the interval, maximum circular spacing of order $k+1$ crossing $O$, and maximum circular spacing of order $q$, respectively.\\
$a_{n,q}(d)$ & {Threshold} for $q$-order circular spacings in~\eqref{eq:spacing-radius-normalization}.\\
$Z_n^{(q)}(r),\ Z_n^{(q+1)}(r,\mathcal S)$ & Counts above $r$ of $q$-order spacings on the circle and $(q+1)$-order spacings wholly in the arc $\mathcal S$.\\
$X_i,\ T_n,\ Y_i^{(q)}$ & Independent exponential random variables of mean one, their sum $T_n=\sum_{i=1}^n X_i$, and the cyclic sum $Y_i^{(q)}=\sum_{j=0}^{q-1}X_{i+j}$.\\
$t_n,\ W_n$ & Deterministic threshold $t_n=nr$ and number of $q$-term window sums above it.\\
$f(n)=O(g(n)),\ f(n)=\Theta(g(n))$ & For nonnegative $f,g$, the respective bounds are $f(n)\leq Cg(n)$ for some $C>0$ and $c_1g(n)\leq f(n)\leq c_2g(n)$ for some $0<c_1<c_2$, in each case for all sufficiently large $n$.\\
$f(n)=o(g(n)),\ f(n)\sim g(n)$ & The ratio $\frac{f(n)}{g(n)}$ tends to $0$ and $1$, respectively, as $n\to\infty$, with $g(n)>0$ for all sufficiently large $n$.\\
$\xi_n=O_p(g(n))$ & For nonnegative $g$ and every $\epsilon>0$, there exists $C>0$ such that $\Pr\{|\xi_n|\leq Cg(n)\}\geq1-\epsilon$ for all sufficiently large $n$.\\
$\xi_n=o_p(g(n))$ & The ratio $\frac{\xi_n}{g(n)}$ converges to zero in probability as $n\to\infty$, with $g(n)>0$ for all sufficiently large $n$.\\
\hline
\end{tabular}
\end{table}

\section{Proof of Proposition~\ref{pro:Explicit-Form}}\label{Sec:Pro-1}

\subsection{Estimates for $\Len(B(x,r)\cap\Omega)$}

Suppose that $\Omega$ satisfies the assumptions of Theorem~\ref{thm:Main1D}.
We first compare arc length with Euclidean distance along a smooth branch.
Let $x=\mathbf u(\tau_0)$ lie in the interior of such a branch. Since
$\mathbf u$ is parameterized by arc length, $\|\mathbf u'(\tau_0)\|=1$.
Taylor's expansion along the branch gives
\begin{equation*}
 \mathbf u(\tau)
 =\mathbf u(\tau_0)
 +(\tau-\tau_0)\mathbf u'(\tau_0)
 +\frac{(\tau-\tau_0)^2}{2}\mathbf u''(\tau_0)
 +o\bigl(|\tau-\tau_0|^2\bigr).
\end{equation*}
For an arc-length parametrization, $\mathbf u'(\tau_0)$ and
$\mathbf u''(\tau_0)$ are orthogonal~\cite{do2016differential}.
Taking the squared norm therefore yields
\begin{equation*}
 \|\mathbf u(\tau)-\mathbf u(\tau_0)\|^2
 =(\tau-\tau_0)^2+o\bigl(|\tau-\tau_0|^3\bigr).
\end{equation*}
Taking square roots, we obtain
\begin{equation}\label{eq: arc=Euclidian_smooth}
 \|\mathbf u(\tau)-\mathbf u(\tau_0)\|
 =|\tau-\tau_0|+o\bigl(|\tau-\tau_0|^2\bigr),
\end{equation}
as $\tau\to\tau_0$ along the same smooth branch.

The same estimate holds along each adjacent branch when $\mathbf u(\tau_0)$ is an
endpoint or non-smooth point. Indeed, bounded curvature implies that
the unit tangent on each adjacent branch extends continuously to the
boundary of that branch and remains Lipschitz there. Expressing the
chord as the integral of this unit tangent gives an error
$O(|\tau-\tau_0|^3)$ between arc length and chord length.
Thus, for both interior points and one-sided limits at branch boundaries,
\begin{equation}\label{eq: arc=Euclidian}
 \|\mathbf u(\tau)-\mathbf u(\tau_0)\|
 =|\tau-\tau_0|+o\bigl(|\tau-\tau_0|^2\bigr),
\end{equation}
where $\tau$ approaches $\tau_0$ along the branch under consideration.

To handle neighborhoods of non-smooth points, we first compare arc length
and Euclidean distance for points $x,y\in\Omega$. There exist constants
$L_\Omega\geq1$ and $\varepsilon_\Omega>0$, depending only on $\Omega$,
such that, for all $x,y\in\Omega$,
\begin{equation}\label{eq:corner-local-separation}
 \Len(x,y)\leq L_\Omega\|x-y\|
 \quad\text{whenever }\|x-y\|<\varepsilon_\Omega.
\end{equation}
On a smooth branch, this follows from the uniform chord--arc estimate.
For points $x,y$ on different branches meeting at a non-smooth point $A$, the tangent rays from $A$ have distinct directions, so the distance between the corresponding points on the rays is bounded below by a positive multiple of $\Len(A,x)+\Len(A,y)$. Since bounded curvature makes each tangent approximation error quadratic in the corresponding arc length, the same type of lower bound holds for $\|x-y\|$ when $x$ and $y$ are sufficiently close to $A$. The curvature bound and the finiteness of the corners make these estimates uniform for nearby parameters. Compactness and injectivity give a positive minimum Euclidean separation for parameter pairs a fixed positive distance apart, completing the proof of~\eqref{eq:corner-local-separation}.

Choose $K_\Omega>4L_\Omega$ and take $4r<\varepsilon_\Omega$. For every $y\in B(x,4r)\cap\Omega$, \eqref{eq:corner-local-separation} gives
\begin{equation}\label{eq:branch-distance}
\Len(x,y)\leq L_\Omega\|x-y\|\leq 4L_\Omega r<K_\Omega r.
\end{equation}
If $\Len(x,A)>K_\Omega r$ for every non-smooth point $A$, the {shortest} subarc from $x$ to $y$ contains no such point, since any point on that subarc is at arc-length distance at most $\Len(x,y)$ from $x$. Hence $B(x,4r)\cap\Omega$ lies on the same smooth branch as $x$.

\begin{lemma}\label{lem:B(x,r)-Omega}
 Under the assumptions of Theorem~\ref{thm:Main1D}, there exist constants
 $C^*\geq2$ and $r_0>0$ such that, for all $0<r<r_0$ and $x\in\Omega$,
 \[
 r\leq\Len(B(x,r)\cap\Omega)\leq C^*r.
 \]
{Moreover, if $x$ is at arc-length distance greater than $K_\Omega r$ from every non-smooth point and greater than $2r$ from each endpoint, if any, then}
 \[
 \Len(B(x,r)\cap\Omega)=2r+o(r^2),
 \]
 uniformly over such $x$.
\end{lemma}
\begin{proof}
 Let $x=\mathbf u(\tau_0)$. We first assume that the additional
 distance conditions in the lemma hold. By
 \eqref{eq:corner-local-separation}, every point of $B(x,r)\cap\Omega$
 is within intrinsic distance $L_\Omega r$ of $x$ and is therefore
 joined to $x$ along the same smooth branch. On each local side,
 the distance from $x$ increases strictly with arc length for sufficiently
 small $r$, by the bounded-curvature estimate for the unit tangent.
{The endpoint condition ensures that neither end of the curve is reached
before $\partial B(x,r)$. For a closed curve, we extend $\mathbf u$
periodically so that local parameter differences in absolute value
coincide with arc lengths.}
 Let $\tau_1<\tau_0<\tau_2$ be the
 parameters of the two intersection points, so that
 \[
 \|\mathbf u(\tau_i)-x\|=r,\quad i=1,2.
 \]
 Applying \eqref{eq: arc=Euclidian} and using
 $|\tau_i-\tau_0|\leq L_\Omega r$, we obtain
 \[
 |\tau_i-\tau_0|=r+o(r^2),\quad i=1,2.
 \]
 Since $\mathbf u$ is parameterized by arc length, it follows that
 \[
 \Len(B(x,r)\cap\Omega)
 =|\tau_1-\tau_0|+|\tau_2-\tau_0|
 =2r+o(r^2).
 \]
 The remainder is uniform in $x$ by the bounded-curvature chord--arc estimate.

We next establish the upper bound for arbitrary $x\in\Omega$.
 Reducing $r_0$ if necessary, assume
 $r_0\leq\varepsilon_\Omega$.
 For $0<r<r_0$, \eqref{eq:corner-local-separation} gives
 \[
 B(x,r)\cap\Omega
 \subseteq\{y\in\Omega:\Len(x,y)\leq L_\Omega r\}.
 \]
 The set on the right consists of arcs extending at most $L_\Omega r$
{from $x$ in each direction, stopping at an endpoint if necessary. Its total length is therefore at most}
 $2L_\Omega r$. Hence
 \[
 \Len(B(x,r)\cap\Omega)\leq2L_\Omega r,
 \]
 and we may take $C^*=2L_\Omega\geq2$.

{For the lower bound, further reduce $r_0$ if necessary so that $r_0\leq\frac{1}{2}$.
On a closed curve, we can follow $\Omega$ from $x$ for a distance $r$
in either direction. If $\Omega$ has endpoints, at least one of the
two subarcs from $x$ to an endpoint has length at least $\frac{1}{2}$,
since their lengths sum to one. Choose a subarc of length $r$
starting at $x$ in an admissible direction. Every point $z$}
 on the chosen subarc satisfies
 $\|z-x\|\leq\Len(x,z)\leq r$, so the entire subarc lies in
 $B(x,r)\cap\Omega$. Since this subarc has length $r$, it follows that
 \[
 \Len(B(x,r)\cap\Omega)\geq r.
 \]
 This completes the proof.
\end{proof}

%
%We now consider the case that $\Omega$ is non-closed, i.e. $\partial\Omega \neq \emptyset$. The curve $\Omega$ then has two endpoints, denoted by $\mathbf{u}(0)$ and $\mathbf{u}(1)$. For sufficiently small $r>0$,  we define
%$$
%\Omega_0= \Omega\cap B(\mathbf{u}(0),2r), \quad  \Omega_1= \Omega\cap B(\mathbf{u}(1), 2r),
%$$
%$$
%\Omega_{\mathrm{main}}=\Omega\backslash \bigl(B(\mathbf{u}(0), 2r) \cup B(\mathbf{u}(1), 2r)\bigr).
%$$
%Clearly, $\Omega =\Omega_{\mathrm{main}}\cup \Omega_0 \cup \Omega_1$ and these sets are pairwise disjoint. According to formula~\eqref{eq: arc=Euclidian}, the length of the curve segment satisfies
%$$r\leq |\Omega_i|\leq 2r+o(r^2),\quad i=0,1. $$
%and hence
%$$
%|\Omega_{\mathrm{main}}|=1-4r+o(r^2).
%$$

\subsection{Proof of Proposition~\ref{pro:Explicit-Form}}\label{sec:Pro-1}

{We first consider a non-closed curve $\Omega$ with endpoints
$\mathbf u(0)$ and $\mathbf u(1)$ and non-smooth points
$\{A_i\}_{i=1}^m$, where $m=0$ if $\Omega$ is smooth.
To apply the preceding estimates, we separate the endpoint and corner
neighborhoods from the rest of $\Omega$. For sufficiently small $r$, define}
\begin{equation*}
	\Omega_i = \{x\in\Omega : \operatorname{Len}(x,\mathbf{u}(i)) \leq 2r\}, \quad i=0,1
\end{equation*}
and 
\begin{equation*}
	\Omega' = \bigcup_{i=1}^{m} \{x\in\Omega : \Len(x,A_i) \leq K_\Omega r\}.
\end{equation*}
Set
\begin{equation*}
	\Omega_{\mathrm{main}} = \Omega \setminus (\Omega_0 \cup \Omega_1 \cup \Omega').
\end{equation*}
Then
\begin{equation*}
\Omega
=
\Omega_{\mathrm{main}}
\cup
(\Omega_0\cup\Omega_1\cup\Omega').
\end{equation*}
For sufficiently small $r$, these neighborhoods of the distinct endpoints
and non-smooth points are pairwise disjoint. Their total length is $O(r)$, since
$K_\Omega$ is fixed; hence $|\Omega_{\mathrm{main}}|=1-O(r)$.
For all $x\in\Omega_{\mathrm{main}}$, the distance conditions in
Lemma~\ref{lem:B(x,r)-Omega} hold, so $B(x,r)\cap\Omega$ lies on the
same smooth branch and has length $2r+o(r^2)$ uniformly.

The following lemma gives the corresponding intensity estimates.
\begin{lemma}\label{lem:Estimation-function-psi}
	Assume that $\Omega$ is non-closed and $r=r_n$ is given by~\eqref{eq:Theorem-radius}.
	\par (1) If $x \in  \Omega_{\mathrm{main}}$, then
	$$
	n\psi^k_{n,r}(x)\sim\frac{n}{k!} (2n r)^k e^{-2n r}\sim e^{-c}.
	$$
	\par (2) If $x \in  \Omega_0\cup\Omega_1\cup\Omega'$, then
	$$
	n\psi^k_{n,r}(x)\leq \frac{n}{k!} (C^*nr)^k e^{-n r},
	$$
	where $C^* \geq 2$ is a constant.
\end{lemma}
\begin{proof}
	(1) For any $x \in  \Omega_{\mathrm{main}}$,
	by Lemma~\ref{lem:B(x,r)-Omega},
	$$
		\mathrm{Len}(B(x,r)\cap \Omega) =  2r+o(r^2).
	$$
	Notice that
	\begin{align*}
	\psi^k_{n,r}(x)
		&=  \frac{1}{k!} [2nr+o(nr^2)]^k e^{-n(2r+o(r^2))} \\
		&\sim \frac{1}{k!} (2n r)^k e^{-2n r}.
	\end{align*}
	Indeed, $$
	\frac{\psi^k_{n,r}(x)}{\frac{1}{k!} (2n r)^k e^{-2n r} }=\left(\frac{2r+o(r^2)}{2r}\right)^k \cdot e^{-o(nr^2)} = 1+o(1).
	$$
	Therefore,
	\begin{align*}
		n\psi^k_{n,r}(x)
		\sim& \frac{n}{k!} (2n r)^k e^{-2n r}\\
		\sim &\frac{n}{k!} [\log n + k \log \log n + c-\log (k!)]^k \cdot \frac{e^{ \log (k!)-c}}{n (\log n)^k}  \\
		\sim &e^{-c}.
	\end{align*}
	
	\par (2) If $x \in \Omega_0 \cup \Omega_1 \cup \Omega'$, then Lemma~\ref{lem:B(x,r)-Omega} implies
	\begin{equation*}
		r \leq \operatorname{Len}(B(x,r) \cap \Omega) \leq C^* r .
	\end{equation*}
	Therefore,
	\begin{equation*}
		n\psi_{n,r}^k(x) \leq \frac{n}{k!} (C^* n r)^k e^{-n r}.
	\end{equation*}

\end{proof}

We now prove Proposition~\ref{pro:Explicit-Form} by applying the preceding estimates to each part of the decomposition of $\Omega$.

\begin{proof}
Set $r=r_n$ as in~\eqref{eq:Theorem-radius}.

\par (1) {\textbf{Non-closed case.}} Recall that $\Omega = \Omega_{\mathrm{main}} \cup \Omega_0 \cup \Omega_1 \cup \Omega'$.
	
	For $x\in\Omega_{\mathrm{main}}$, where $|\Omega_{\mathrm{main}}|=1-O(r)$, part~(1) of Lemma~\ref{lem:Estimation-function-psi} gives
	\begin{equation*}
		\begin{aligned}
		n\int_{\Omega_\mathrm{main}} \psi_{n,r}^k(x)\,\mathrm{d}s 
		&\sim \frac{n}{k!} (2n r)^k e^{-2n r} (1 - O(r)) \\
		&\sim \frac{n}{k!} (2n r)^k e^{-2n r} \sim e^{-c}.
		\end{aligned}
	\end{equation*}
	
	For $x\in\Omega_0\cup\Omega_1$, where $|\Omega_0\cup\Omega_1|=O(r)$, part~(2) of Lemma~\ref{lem:Estimation-function-psi} gives
	\begin{equation*}
	 	\begin{aligned}
	 		n \int_{\Omega_0 \cup \Omega_1} \psi_{n,r}^k(x)\,\mathrm{d}s 
	 		\leq &O(r) \frac{n}{k!} (C^*nr)^k e^{-n r} \\
	 		=& O\bigl((nr)^{k+1}e^{-nr}\bigr) = o(1).
	 	\end{aligned}
	\end{equation*}
	
	If $\Omega$ is smooth, then $\Omega' = \emptyset$, so 
	$n\int_{\Omega'} \psi_{n,r}^k(x) \, \mathrm{d}s = 0$. If $\Omega$ has non-smooth points (with $m>0$), then $|\Omega'| = O(r)$, and by part~(2) of Lemma~\ref{lem:Estimation-function-psi},
	\begin{equation*}
		\begin{aligned}
			n \int_{\Omega'} \psi_{n,r}^k(x) \, \mathrm{d}s
			&\leq O(r) \frac{n}{k!} (C^* n r)^k e^{-n r} \\
			&=  O\bigl((nr)^{k+1}e^{-nr}\bigr) = o(1).
		\end{aligned}
	\end{equation*}
	Combining the above estimates, we obtain
	\begin{equation*}
		\begin{aligned}
			n\int_{\Omega}\psi_{n,r}^k(x)\,\mathrm{d}s
			&= \biggl( \int_{\Omega_{\mathrm{main}}} + \int_{\Omega_0\cup\Omega_1} + \int_{\Omega'} \biggr) n\psi_{n,r}^k(x)\,\mathrm{d}s \\
			&= e^{-c} + o(1) \sim e^{-c}.
		\end{aligned}
	\end{equation*}

	\par (2) \textbf{Closed case.} 
Since $\Omega$ has no endpoints, only the non-smooth points need to be
separated out. As before, let $\Omega'$ consist of all $x\in\Omega$
satisfying $\Len(x,A_i)\leq K_\Omega r$ for at least one non-smooth
point $A_i$, and set $\Omega_{\mathrm{main}}=\Omega\setminus\Omega'$.
Then $\Omega=\Omega_{\mathrm{main}}\cup\Omega'$, with
$\Len(\Omega')=O(r)$.

{Applying the same estimate on $\Omega_{\mathrm{main}}$ gives}
	\begin{equation*}
		n\int_{\Omega_\mathrm{main}}\psi_{n,r}^k(x)\,\mathrm{d}s
		\sim \frac{n}{k!}(2nr)^k e^{-2nr}
		\sim e^{-c}.
	\end{equation*}
	
	If $\Omega$ is smooth, we similarly have
	$n\int_{\Omega'} \psi_{n,r}^k(x) \, \mathrm{d}s = 0$.
	If there are $m>0$ non-smooth points, the same estimate as before gives
	\begin{equation*}
			n \int_{\Omega'} \psi_{n,r}^k(x) \, \mathrm{d}s
			\leq O(r) \frac{n}{k!} (C^* n r)^k e^{-n r}  = o(1).
	\end{equation*}	
	Therefore, 
	\begin{equation*}
		\begin{aligned}
			n\int_{\Omega}\psi_{n,r}^k(x)\,\mathrm{d}s
			=&
			n\int_{\Omega_\mathrm{main}}\psi_{n,r}^k(x)\,\mathrm{d}s
			+
			n\int_{\Omega'}\psi_{n,r}^k(x)\,\mathrm{d}s \\
			=& e^{-c} + o(1) \sim e^{-c}.
		\end{aligned}
	\end{equation*}
	This completes the proof.
	
\end{proof}

\section{Proof of Proposition~\ref{pro:conclusion-1}: Part One}

\subsection{An Auxiliary Integral Estimate}

Define
\begin{equation}\label{eq:def-vy-x}
	v_{y\backslash x}=|B(y,r)\cap \Omega|-|B(x,r)\cap B(y,r)\cap \Omega|.
\end{equation}
We first establish estimates for the function $v_{y\backslash x}$.

\begin{figure}[htbp]
	\begin{center}
		\scalebox{0.5}[0.5]{
			\includegraphics{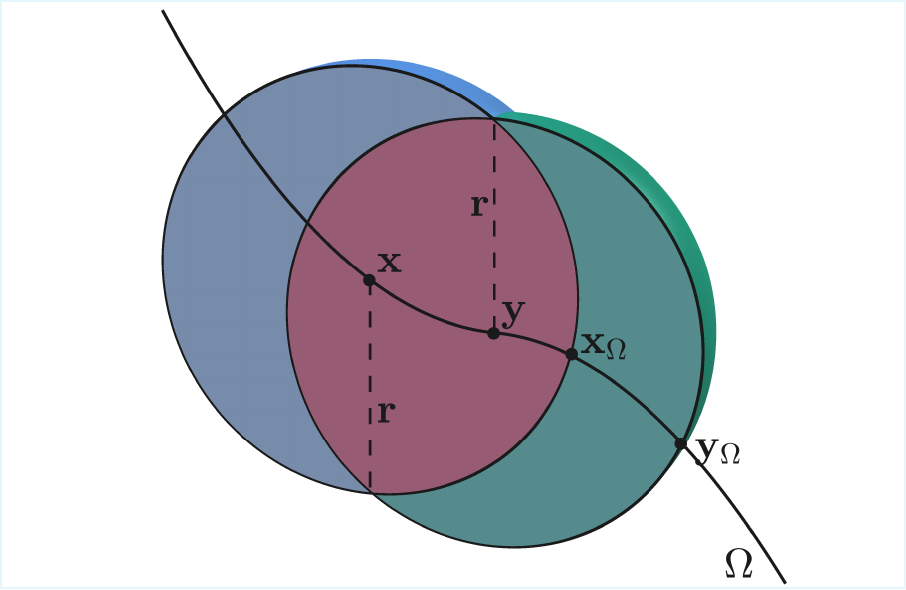}}
		\caption{Illustration of Lemma~\ref{lem:vy-x}}
		\label{fig:lemma3}
	\end{center}
\end{figure}

\begin{lemma} \label{lem:vy-x}
	Under the assumptions of Theorem~\ref{thm:Main1D},
	suppose that $\Omega$ is $C^2$-smooth. Let $x\in\Omega$ and $y\in B(x,r)\cap\Omega$ satisfy
	$$
	0<d_0<\Len(\Omega|_{x,y}).
	$$
{If $\Omega$ is closed or if $\Len(y,\partial\Omega)\geq\frac{3r}{2}$ when $\Omega$ has endpoints, then}
	\begin{equation*}
		v_{y\backslash x}\geq d_0+o(r^2),
		\quad r\to0.
	\end{equation*}
\end{lemma}

\begin{proof}
	Orient $\Omega$ from $x$ toward $y$. {On a closed curve, follow the shorter subarc.}
	Let $x_\Omega$ and $y_\Omega$ be the first points at which
	$\Omega$ meets $\partial B(x,r)$ and $\partial B(y,r)$
	when followed in this direction from $x$ and $y$, respectively.
	By the smooth chord--arc
	estimate~\eqref{eq: arc=Euclidian_smooth}, we obtain
	\[
	\Len(\Omega|_{x,x_\Omega})=r+o(r^2),
	\quad
	\Len(\Omega|_{y,y_\Omega})=r+o(r^2).
	\]
	It follows that (see Fig.~\ref{fig:lemma3})		
	\begin{equation*}
		\begin{aligned}	
			v_{y\backslash x}=&|B(y,r)\cap \Omega|-|B(x,r)\cap B(y,r)\cap \Omega|\\
			=&\Len(\Omega|_{y_\Omega,x_\Omega})\\
			=&\Len(\Omega|_{x, y})+\Len(\Omega|_{y, y_\Omega})- \Len(\Omega|_{x,x_\Omega})\\
			=& \Len(\Omega|_{x, y})+(r+o(r^2))-(r+o(r^2))\\
			\geq & d_0+o(r^2).
		\end{aligned}	
	\end{equation*}	
	This completes the proof.
\end{proof}

If we specify
$$
d_0=\left(\frac{r}{2n}\right)^{\frac{1}{2}}=\frac{\Theta((\log n)^{\frac{1}{2}})}{2n}=o(r),
$$
then for sufficiently large $n$,
$
0<d_0<r,
$
and	$n d_0 =\frac{1}{2}(2nr)^{\frac{1}{2}}$.

{For a non-closed $C^2$-smooth curve, we separate the contribution from points near the endpoints. For $x\in\Omega$, let}
\begin{equation*}
	\begin{split}
		&\Gamma_1(x)=\left\{y\in B(x,r)\cap \Omega: \Len(\Omega|_{y,x})\leq d_0\right\}, \\
		&\Gamma_2(x)  
=\left\{y\in B(x,r)\cap \Omega: \Len(\Omega|_{y,x})> d_0; \Len(y,\partial\Omega)>\frac{3r}{2} \right \},\\
		&\Gamma_3(x)=(B(x,r)\cap\Omega)\setminus(\Gamma_1(x)\cup\Gamma_2(x)).
	\end{split}
\end{equation*}	
For sufficiently small $r$, the ball cannot meet both endpoint neighborhoods, since the endpoints have positive Euclidean separation. Then $B(x,r)\cap \Omega = \Gamma_1(x)\cup\Gamma_2(x)\cup\Gamma_3(x)$.
In addition,  $|\Gamma_1(x)|\leq 2 d_0$, $|\Gamma_3(x)| \leq  \frac{3r}{2}$, and by Lemma~\ref{lem:B(x,r)-Omega},
$$
|\Gamma_2(x)|  \leq \mathrm{Len}( B(x,r)\cap \Omega) \leq C^*r.
$$
Let $Z_3$ be a Poisson random variable with mean $n v_{y \setminus x}$, where $v_{y \setminus x}$ is defined in~\eqref{eq:def-vy-x}.
For $i=1,2,3$, define
\begin{equation*}
	A_i=\frac{1}{n   r} \int_{\Gamma_i(x)}n\Pr\{Z_3=k-1-j\}\,\mathrm{d}s,
\end{equation*}
where $j=0,1,\cdots,k-1$.
We have the following estimates.
\begin{lemma}\label{lem:A_i}
	Let $r=r_n$ be given by~\eqref{eq:Theorem-radius}.
{	For $k\geq1$ and $j=0,\ldots,k-1$, if $\Omega$ is non-closed and}
	$C^2$-smooth, then, uniformly in $x\in\Omega$,
	$A_i = o(1)$ for $i=1,2$, and $A_3 \leq \frac{3}{2}$.
\end{lemma}
\begin{proof} We give the proof for $j=0$; the other cases follow by the same argument.
	
	\par Step 1: Show that $A_1=o(1)$.
	\begin{equation*}
		\begin{aligned}
		A_1&=\frac{1}{n  r} \int_{\Gamma_1(x)}n\Pr\{Z_3=k-1\}\,\mathrm{d}s\\
		   &\leq \frac{1}{n r} n |\Gamma_1(x)|
		   \leq \Theta(1)\frac{ d_0 }{ r }  =o(1).
		\end{aligned}
	\end{equation*}

	\par Step 2: Show that $A_2=o(1)$. For any $y\in \Gamma_2(x)$,  Lemma~\ref{lem:vy-x} gives
	\begin{equation*}
		n v_{y\backslash x}\geq nd_0+o(nr^2) = \frac{1}{2}\sqrt{2nr} + o(nr^2),
	\end{equation*}	
	and 
	$
	nv_{y\backslash x} \leq 2nr + o(nr^2).
	$
	Hence,
	\begin{equation*}
		\begin{aligned}
			A_2
			&=\frac{1}{nr} \int_{\Gamma_2(x)}n\Pr\{Z_3=k-1\}\,\mathrm{d}s\\
			&\leq\frac{1}{nr} \int_{\Gamma_2(x)}\frac{n(2nr+o(nr^2) )^{k-1}e^{-nd_0-o(nr^2)}}{(k-1)!}\, \mathrm{d}s\\
			&\leq\frac{|\Gamma_2(x)|}{nr}  \frac{n[2nr+o(nr^2) ]^{k-1}e^{-\frac{1}{2}(2nr)^{\frac{1}{2}}  }}{(k-1)!} e^{-o(nr^2)}\\
			&\leq 
			\frac{\Theta(1)[2nr+o(nr^2) ]^{k-1}e^{- \frac{1}{2}\left(2nr\right)^{\frac{1}{2}} }}{(k-1)!}e^{-o(nr^2)}\\
			&\leq \Theta\Bigl( [2nr+o(nr^2) ]^{k-1} e^{-\frac{1}{2}\sqrt{2nr}} \Bigr) = o(1).
		\end{aligned}
	\end{equation*}
	
	\par Step 3: Show that $A_3\leq \frac{3}{2}$. Since
	$     |\Gamma_3(x)|\leq \frac{3r}{2} $,
	\begin{equation*}
		\begin{aligned}
			A_3&=\frac{1}{nr} \int_{\Gamma_3(x)}n\Pr\{Z_3=k-1\}\,\mathrm{d}s\\
		&\leq  \frac{1}{  r} |\Gamma_3(x)|
		\leq  \frac{1}{  r}\frac{3r}{2} =   \frac{3}{2}.
		\end{aligned}
	\end{equation*}
	
\end{proof}

{A closed $C^2$-smooth curve has no endpoints, so only two sets are needed in the decomposition of $\Omega\cap B(x,r)$. We write}
\begin{equation}\label{eq:Gamma_i'}
	\begin{aligned}
		\Gamma_1'(x) &= \left\{ y \in B(x,r)\cap \Omega : \operatorname{Len}(\Omega|_{y,x}) \leq d_0 \right\}, \\
		\Gamma_2'(x) &= \Omega \cap B(x,r) \setminus \Gamma_1'(x).
	\end{aligned}
\end{equation}
{The estimates for $A_1$ and $A_2$ in the proof of Lemma~\ref{lem:A_i} apply to these two sets and give the following result.}
\begin{lemma}\label{lem:closed_A_i}	
{Let $r=r_n$ as in~\eqref{eq:Theorem-radius} and $k\geq1$.
If $\Omega$ is closed and $C^2$-smooth, then for $j=0,\ldots,k-1$,
uniformly in $x\in\Omega$,}
	\begin{equation*}
		\frac{1}{nr} \int_{\Gamma_1'(x)\cup \Gamma_2'(x)} n\Pr\{ Z_3 = k-1-j \}\,\mathrm{d}s = o(1).
	\end{equation*}
\end{lemma}

\subsection{An integral estimate for the Poisson process}

\begin{proposition}\label{proposition1}
	Under the assumptions of Theorem~\ref{thm:Main1D}, let \(r=r_n\), and let $Z_3$ be a Poisson
	random variable with mean $n v_{y\setminus x}$, as defined above. Then,
	for each $j=0,1,\ldots,k-1$,
	\begin{equation*}
		\frac{1}{nr}
		\int_{\Omega} n\psi^{k}_{n,r}(x)\,\mathrm{d}s_1
		\int_{B(x,r)\cap \Omega}
		n\Pr\{Z_3=k-1-j\}\,\mathrm{d}s_2
		=o(1).
	\end{equation*}
\end{proposition}

\begin{proof} 
{We begin with a non-closed $C^2$-smooth curve. The argument}
	is the same for all $j=0,1,\ldots,k-1$, so we write it for $j=0$.
	
	For \(x\in\Omega\), recall the decomposition 
	\begin{equation*}
		B(x,r)\cap\Omega=\Gamma_1(x)\cup\Gamma_2(x)\cup\Gamma_3(x).
	\end{equation*} 
	By Proposition~\ref{pro:Explicit-Form} and Lemma~\ref{lem:A_i}, we have
	\begin{equation*}
		\begin{aligned}
			&\frac{1}{nr}
			\int_{\Omega}n\psi^{k}_{n,r}(x)\,\mathrm{d}s_1
			\int_{\Gamma_1(x)\cup\Gamma_2(x)}
			n\Pr\{Z_3=k-1\}\,\mathrm{d}s_2 \\
			=&o(1).
		\end{aligned}
	\end{equation*}
	It remains to estimate the contribution from \(\Gamma_3(x)\), which
	corresponds to points near the endpoints of the curve.
	
	Let
	\begin{equation*}
		\Omega^*=\{x\in\Omega:\Len(x,\partial\Omega)\leq 3r\}.
	\end{equation*}
	Then $|\Omega^*|\leq 6r$. For $x\in\Omega^*$, the bounds $r\leq |B(x,r)\cap\Omega|\leq C^*r$ in Lemma~\ref{lem:B(x,r)-Omega}, together with the definition of $\psi^k_{n,r}(x)$, give
	\begin{equation*}
		n\psi^k_{n,r}(x)\leq \frac{n}{k!} (C^*nr)^k e^{-n r}.
	\end{equation*}
	Thus,
	\begin{equation*}
		n \int_{\Omega^*} \psi^k_{n,r}(x)\, \mathrm{d}s_1
		\leq  6r  \frac{n}{k!} (C^*nr)^k e^{-n r}=o(1).
	\end{equation*}
	As a result, by Lemma~\ref{lem:A_i},
	\begin{equation*}
		\begin{aligned}
			&	\frac{1}{nr}\int_{\Omega^*}n\psi^{k}_{n,r}(x)\, \mathrm{d}s_1  \int_{\Gamma_3(x)}n\Pr\{Z_3=k-1\}\,\mathrm{d}s_2\\
			\leq &  \,o(1)\cdot \frac{3}{2}=o(1).
		\end{aligned}
	\end{equation*}
	
	\par If $x\in\Omega\setminus\Omega^*$, then
$\Len(x,\partial\Omega)>3r$.
For $y\in B(x,r)\cap\Omega$, \eqref{eq:corner-local-separation}
gives $\Len(x,y)\leq L_\Omega r$. Thus, by the uniform estimate
\eqref{eq: arc=Euclidian_smooth},
\[
\Len(x,y)=\|x-y\|+o(r^2)\leq r+o(r^2).
\]
By the triangle inequality for the arc-length distance,
we obtain, for sufficiently small $r$,
\[
\begin{aligned}
\Len(y,\partial\Omega)
\geq&\Len(x,\partial\Omega)-\Len(x,y)\\
>&2r+o(r^2)>\frac{3r}{2}.
\end{aligned}
\]
It follows that $\Gamma_3(x)=\emptyset$ and hence
	\begin{equation*}
			\frac{1}{nr}\int_{\Omega\backslash\Omega^*}n\psi^{k}_{n,r}(x) \,\mathrm{d}s_1  \int_{\Gamma_3(x)}n\Pr\{Z_3=k-1\}\,\mathrm{d}s_2=0.
	\end{equation*}
	Therefore, using $\Omega=\Omega^*\cup(\Omega\backslash\Omega^*)$, we obtain
	\begin{equation*}
			\frac{1}{nr}\int_{\Omega }n\psi^{k}_{n,r}(x)\, \mathrm{d}s_1  \int_{\Gamma_3(x)}n\Pr\{Z_3=k-1\}\, \mathrm{d}s_2=o(1).
	\end{equation*}	
{Together with the bounds for $A_1$ and $A_2$, this completes the proof for smooth curves with endpoints.}
	
	If $\Omega$ is closed and $C^2$-smooth, the boundary term is absent. Hence the
	same argument applies with the decomposition
	$\Omega\cap B(x,r)=\Gamma'_1(x)\cup\Gamma'_2(x)$ in~\eqref{eq:Gamma_i'}.
	Together with Lemma~\ref{lem:closed_A_i} and
	Proposition~\ref{pro:Explicit-Form}, this proves the desired result.
	
	It remains to consider the piecewise $C^2$ case with finitely many
	non-smooth points $\{A_i\}_{i=1}^m$. Recall that the neighborhood of these points is
	\begin{equation*}
		\Omega'=\bigcup_{i=1}^{m}\{x\in\Omega:\Len(x,A_i)\leq K_\Omega r\}.
	\end{equation*}
	By the estimates used in the proof of Proposition~\ref{pro:Explicit-Form},
	we have
	\begin{equation*}
		n\int_{\Omega'}\psi^k_{n,r}(x)\,\mathrm{d}s=o(1).
	\end{equation*}
	Moreover, Lemma~\ref{lem:B(x,r)-Omega} gives, uniformly in $x\in\Omega$,
	\begin{equation*}
		\begin{aligned}
			&\frac{1}{nr}\int_{B(x,r)\cap\Omega}
			n\Pr\{Z_3=k-1-j\}\,\mathrm{d}s_2 \\
			\leq&
			\frac{1}{r}\mathrm{Len}(B(x,r)\cap\Omega) 
			\leq C^*.
		\end{aligned}
	\end{equation*}
	Hence, for each $j=0,1,\ldots,k-1$,
	\begin{equation}\label{eq:non-smooth-region}
		\begin{aligned}
		&\frac{1}{nr}
		\int_{\Omega'}
		n\psi^{k}_{n,r}(x)\,\mathrm{d}s_1
		\int_{B(x,r)\cap \Omega}
		n\Pr\{Z_3=k-1-j\}\,\mathrm{d}s_2 \\
		\leq & \, o(1) \cdot C^*
		=
		o(1).
		\end{aligned}
	\end{equation}
	
	For $x\in\Omega\setminus\Omega'$ and $y\in B(x,r)\cap\Omega$,
	both $B(x,r)\cap\Omega$ and $B(y,r)\cap\Omega$ lie on the same
	smooth branch for sufficiently small $r$, by~\eqref{eq:branch-distance}
	and the inclusions $B(y,r)\subseteq B(x,2r)\subseteq B(x,4r)$.
{The estimates of Lemma~\ref{lem:A_i} therefore hold uniformly for
$x\in\Omega\setminus\Omega'$ on a non-closed curve, with the contribution
from $\Omega^*$ treated separately as above. On a closed curve,
Lemma~\ref{lem:closed_A_i} gives the corresponding estimate directly.
In either setting, restricting the outer integral to $\Omega\setminus\Omega'$ gives}
\begin{equation}\label{eq:smooth-region}
		\begin{aligned}
		&\frac{1}{nr}
		\int_{\Omega\setminus\Omega'}
		n\psi^{k}_{n,r}(x)\,\mathrm{d}s_1
		\int_{B(x,r)\cap \Omega}
		n\Pr\{Z_3=k-1-j\}\,\mathrm{d}s_2 \\
		&=o(1).
		\end{aligned}
	\end{equation}
	Combining \eqref{eq:non-smooth-region} and \eqref{eq:smooth-region} yields the proposition for piecewise $C^2$
	curves.
\end{proof}

\section{Proof of Proposition~\ref{pro:conclusion-1}: Part Two}\label{sec:Pro-2}
We first establish the minimum-degree limit for the Poisson process $\mathcal P_n$. De-Poissonization then gives the limit for the uniform $n$-point sample $\chi_n$, proving Proposition~\ref{pro:conclusion-1}.

\subsection{Poissonized version of Proposition~\ref{pro:conclusion-1}}

We first recall the definition of a homogeneous Poisson
point process on $\Omega$ with respect to arc-length measure.
For $n>0$, a point process $\mathcal P_n$ on the unit-length
curve $\Omega$ is called a homogeneous Poisson point process
of intensity $n$ if it satisfies the following two properties:
\begin{enumerate}[label=(\arabic*)]
	\item For any measurable subset $A\subseteq\Omega$,
	the number of points $\mathcal P_n(A)$ follows a Poisson
	distribution with mean $n|A|$, where $|A|$ denotes the
	arc length of $A$, i.e.,
	\[
	\Pr\{\mathcal{P}_n(A)=j\}=\frac{e^{-n|A|}(n|A|)^j}{j!},\quad j=0,1,2,\dots
	\]
	\item For any finite collection of pairwise disjoint measurable sets $A_1,\dots,A_K$, the corresponding counting variables $\mathcal{P}_n(A_1),\dots,\mathcal{P}_n(A_K)$ are mutually independent.
\end{enumerate}
For any measurable $A\subseteq\Omega$ with $|A|>0$,
conditional on $\mathcal P_n(A)=j$, the $j$ points
in $A$ are independently and uniformly distributed
with respect to arc length on $A$.
For each positive integer $n$, the conditional distribution of $\mathcal P_n$ given $\mathcal P_n(\Omega)=n$ is therefore the distribution of $\chi_n$.
Taking $A=\Omega$ in property~(1) and using $|\Omega|=1$, we obtain $\mathcal P_n(\Omega)\sim\mathrm{Poisson}(n)$.
Thus, for fixed $k$,
\begin{equation}\label{eq:poisson-total-count-tail}
\Pr\{\mathcal P_n(\Omega)\leq k+1\}
=e^{-n}\sum_{j=0}^{k+1}\frac{n^j}{j!}=o(1).
\end{equation}

We adapt the proof of Theorem~6.7 in~\cite{Penrose-RGG-book}
to a Poisson process supported on $\Omega$.

\begin{lemma}\label{lem:Poisson-approximation}
Let $\mathcal P_\lambda$ be a Poisson point process on $\Omega$
with intensity measure $\lambda\,\mathrm ds$, where $\lambda>0$.
For $r>0$ and an integer $k\geq0$, let $W'_{k,\lambda}(r)$ count
the vertices of degree $k$ in $G(\mathcal P_\lambda,r)$.
For $x\in\Omega$, set $B_x=B(x,r)\cap\Omega$ and
$\mathcal P_\lambda^x=\mathcal P_\lambda\cup\{x\}$. Define
\[
\begin{aligned}
J_1={}&\lambda^2\int_\Omega \mathrm ds_1
\int_{B(x,3r)\cap\Omega}\mathrm ds_2 \Pr\{\mathcal P_\lambda(B_x)=k\}
\Pr\{\mathcal P_\lambda(B_y)=k\},\\
J_2={}&\lambda^2\int_\Omega \mathrm ds_1
\int_{B(x,3r)\cap\Omega}\mathrm ds_2\Pr\{\mathcal P_\lambda^y(B_x)=k,\,
\mathcal P_\lambda^x(B_y)=k\}. 
\end{aligned}
\]
Then
\[
d_{\mathrm{TV}}\!\left(W'_{k,\lambda}(r),
\mathrm{Poisson}\!\left(\mathbb E[W'_{k,\lambda}(r)]\right)\right)
\leq 3(J_1+J_2),
\]
where $d_{\mathrm{TV}}$ denotes total variation distance and
$\mathrm{Poisson}(\mu)$ denotes the Poisson distribution with mean $\mu$.
\end{lemma}

\begin{proof}
In the argument of~\cite[Thm.~6.7]{Penrose-RGG-book}, replace the
hypercubes by $\ell$ disjoint subarcs of equal length partitioning
$\Omega$. Let $W_\ell$ count the subarcs containing at least one
vertex of degree $k$. Joining subarcs at Euclidean distance at most
$2r$ gives a dependency graph for the corresponding indicators
by spatial independence. Any two points in neighboring subarcs
are at distance at most $2r+\frac{2}{\ell}<3r$ for large $\ell$.

In the dependency graph bound~\cite[Thm.~2.1, eq.~(6.7)]{Penrose-RGG-book},
bound each indicator by the number of degree-$k$ vertices in its subarc.
The Palm identities~\cite[Thm.~1.6]{Penrose-RGG-book}, obtained here
by conditioning on the total point count, then bound the two sums by
$J_1$ and $J_2$, respectively. Indeed, the products of subarcs
in each sum are disjoint subsets of $\{(x,y)\in\Omega^2:\|x-y\|\leq3r\}$,
with diagonal products included only in the first sum.
Thus $d_{\mathrm{TV}}(W_\ell,\mathrm{Poisson}(\mathbb E W_\ell))\leq3(J_1+J_2)$.
Almost surely, all sample points eventually lie in distinct subarcs,
so $W_\ell=W'_{k,\lambda}(r)$ eventually. Since
$W_\ell\leq\mathcal P_\lambda(\Omega)$, the means also converge
by dominated convergence, giving the result as $\ell\to\infty$.
\end{proof}

Let $\lambda=n$ and $r=r_n$. The one-point
Palm identity~\cite[Theorem~1.6]{Penrose-RGG-book} gives
\[
\begin{aligned}
\mathbb E[W'_{k,n}(r)]
=&n\int_\Omega
\Pr\left\{\mathcal P_n(B(x,r)\cap\Omega)=k\right\}\,\mathrm ds\\
=&n\int_\Omega\psi^k_{n,r}(x)\,\mathrm ds
\sim e^{-c},
\end{aligned}
\]
where the asymptotic relation follows from
Proposition~\ref{pro:Explicit-Form}.
For $0\leq j<k$, the same Palm identity and the Poisson
probability mass function give
\[
\begin{aligned}
\mathbb E[W'_{j,n}(r)]
=&\frac{k!}{j!}n\int_\Omega
\bigl(n|B(x,r)\cap\Omega|\bigr)^{j-k}
\psi^k_{n,r}(x)\,\mathrm ds\\
\leq&\frac{k!}{j!}(nr)^{j-k}
\mathbb E[W'_{k,n}(r)]=o(1),
\end{aligned}
\]
where the inequality follows from $j-k<0$ and the lower bound
$|B(x,r)\cap\Omega|\geq r$ in Lemma~\ref{lem:B(x,r)-Omega}.
The last equality follows from $nr\to\infty$ and
$\mathbb E[W'_{k,n}(r)]\to e^{-c}$.
Since $k$ is fixed, Markov's inequality gives
\begin{equation}\label{eq:poisson-low-degree-absence}
\Pr\!\left\{\sum_{j=0}^{k-1}W'_{j,n}(r_n)>0\right\}
\leq\sum_{j=0}^{k-1}\mathbb E[W'_{j,n}(r_n)]=o(1).
\end{equation}
For $k=0$, both sums are empty.

The Poissonized statement is as follows.
\begin{proposition}\label{pro:Poisson-Version}
	Under the assumptions of Theorem~\ref{thm:Main1D},
	\begin{equation}\label{eq:concusion-1-Poisson}
		\lim_{n\to\infty}\Pr\left\{\rho(\mathcal{P}_n;\delta\geq k+1)\leq r_n\right\} = \exp\!\left(-e^{-c}\right).
	\end{equation}
\end{proposition}

\subsection{Proof of Proposition~\ref{pro:Poisson-Version}}\label{sec:sub-Proof-Poisson-Version}
Following Penrose's approach, we prove Proposition~\ref{pro:Poisson-Version}
for the curve-supported one-dimensional model. The analogous result for two dimensions is given in~\cite{Ding2025-IEEETON}.

For fixed $n$ and $x,y\in \Omega\subset\mathbb{R}^3$, let
$$
v_x=|B(x,r)\cap \Omega |, \quad v_y=|B(y,r)\cap \Omega |, $$
$$ v_{x,y}=|B(x,r)\cap B(y,r)\cap \Omega|,$$
$$v_{x\backslash y}=v_x-v_{x,y},\quad v_{y\backslash x}=v_y-v_{x,y}.
$$
Following~\cite{Penrose-k-connectivity} and Section~7 of~\cite{Penrose97:longest-edge}, we decompose the error terms as follows.
$$
I_1=n^2\int_{\Omega} \mathrm{d}s_1\int_{\Omega\cap B(x,3r)}\mathrm{d}s_2 \psi^k_{n,r}(y)\psi^{k}_{n,r}(x),
$$
$$
I_2=n^2\int_{\Omega} \mathrm{d}s_1\int_{\Omega\cap B(x, r)}\mathrm{d}s_2 \Pr\{Z_1+Z_2=Z_1+Z_3=k-1\},
$$
\begin{equation*}
\begin{aligned}
I_3={}&n^2\int_{\Omega}\mathrm{d}s_1
\int_{(\Omega\cap B(x,3r))\setminus B(x,r)}\mathrm{d}s_2 \Pr\{Z_1+Z_2=Z_1+Z_3=k\},
\end{aligned}
\end{equation*}
where $Z_1,Z_2,Z_3$ are independent Poisson variables with means
$nv_{x,y},nv_{x\backslash y},nv_{y\backslash x}$, respectively. For $\lambda=n$ and $r=r_n$, we have
$J_1=I_1$ and $J_2=I_2+I_3$. Indeed, each inserted point contributes
one to the degree of the other exactly when $\|x-y\|\leq r$.
Thus, by Lemma~\ref{lem:Poisson-approximation}, it suffices to show
that $I_1,I_2,I_3\to0$ as $n\to\infty$.
We establish these limits in the following three claims.

\begin{claim}\label{claim:I-1}
	$I_1\rightarrow 0$ as $n\rightarrow \infty$.
\end{claim}
\begin{proof}
The estimates in Lemma~\ref{lem:Estimation-function-psi}, together with
Lemma~\ref{lem:B(x,r)-Omega}, imply that, uniformly for all $y\in\Omega$,
\begin{equation*}
	n\psi^k_{n,r}(y)
	\leq
	\frac{n}{k!} (C^*nr)^k e^{-n r}.
\end{equation*}
Moreover, Lemma~\ref{lem:B(x,r)-Omega} applied with radius $3r$ gives
$$
\mathrm{Len}(B(x,3r)\cap\Omega)=O(r).
$$
Therefore,
\begin{equation*}
	\begin{aligned}
		&I_1\\
	=&n^2\int_{\Omega} \,\mathrm{d}s_1\int_{{\Omega}\cap B(x,3r)}\,\mathrm{d}s_2 \psi^k_{n,r}(y)\psi^{k}_{n,r}(x)\\
	=& \int_{\Omega} n\psi^{k}_{n,r}(x)\,\mathrm{d}s_1 \int_{B(x,3r)\cap \Omega}n\psi^{k}_{n,r}(y)\,\mathrm{d}s_2\\
	\leq&\int_{\Omega} n\psi^{k}_{n,r}(x)\,\mathrm{d}s_1 \int_{B(x,3r)\cap \Omega}\frac{n}{k!} (C^*nr)^k e^{-n r} \,\mathrm{d}s_2\\
	\leq & O(1)\frac{n}{k!}(C^*nr)^k e^{-n r} \cdot O(r)\\
	= & O\!\left((nr)^{k+1}e^{-nr}\right) = o(1).
	\end{aligned}
\end{equation*}
\end{proof}

\begin{claim}\label{claim:I-2}
	$I_2\rightarrow 0$ as $n\rightarrow \infty$.
\end{claim}
\begin{proof}
	If $k=0$, then $I_2=0$, since the event in its integrand requires
	a nonnegative Poisson count to equal $-1$. We may therefore assume
	$k\geq1$ in the following argument.
	By independence,
	$Z_1+Z_2$ and $Z_3$ are Poisson variables with means $nv_x$ and
	$nv_{y\backslash x}$, respectively.
	Notice that
 	\begin{equation*}
 		\begin{aligned}
	 		&\Pr\{Z_1+Z_3=k-1| Z_1+Z_2=k-1\}\\
	 		=&\sum_{j=0}^{k-1}\Pr\{Z_1+Z_3=k-1;Z_1=j\mid Z_1+Z_2=k-1\}\\
	 		\leq&\sum_{j=0}^{k-1}\Pr\{Z_3=k-1-j |Z_1+Z_2=k-1\}\\
	 		=&\sum_{j=0}^{k-1}\Pr\{ Z_3=k-1-j\}.
 		\end{aligned}
 	\end{equation*}
	
For any $x\in\Omega$, the relation 
$\psi^{k}_{n,r}(x)=\frac{n|B(x,r)\cap\Omega|}{k}\psi^{k-1}_{n,r}(x)$ 
together with Lemma~\ref{lem:B(x,r)-Omega}, which gives $r\leq|B(x,r)\cap\Omega|$, yields
$
\psi^{k-1}_{n,r}(x)\leq \frac{k}{nr}\psi^{k}_{n,r}(x)
$.
Therefore,
\begin{equation*}
	\begin{aligned}
		&I_2\\
		=&n^2\int_{\Omega} \mathrm{d}s_1\int_{\Omega\cap B(x,r)}\mathrm{d}s_2 \Pr\{Z_1+Z_2=Z_1+Z_3=k-1\}\\
		=&n^2\int_{\Omega} \mathrm{d}s_1\int_{\Omega\cap B(x,r)}\mathrm{d}s_2
		\Pr\{Z_1+Z_2=k-1\}\\
		& \cdot \Pr\{Z_1+Z_3=k-1|Z_1+Z_2=k-1\}\\
		=& n \int_{\Omega}\Pr\{Z_1+Z_2=k-1\}\, \mathrm{d}s_1\\
		&\cdot\int_{\Omega\cap B(x,r)}n\Pr\{Z_1+Z_3=k-1|Z_1+Z_2=k-1\}\,\mathrm{d}s_2\\
		\leq & n\int_{\Omega}\Pr\{Z_1+Z_2=k-1\}\, \mathrm{d}s_1\\
		& \cdot\left\{\sum_{j=0}^{k-1}\int_{\Omega\cap B(x,r)}n\Pr\{Z_3=k-1-j\}\,\mathrm{d}s_2\right\}\\
		=& \sum_{j=0}^{k-1} \int_{\Omega}n\psi^{k-1}_{n,r}(x)\, \mathrm{d}s_1 \int_{\Omega\cap B(x,r)}n\Pr\{Z_3=k-1-j\}\,\mathrm{d}s_2\\
		\leq& k\sum_{j=0}^{k-1}\frac{1}{nr}
        \int_\Omega n\psi^k_{n,r}(x)  \\
        & \cdot\left\{ \int_{B(x,r)\cap\Omega} n\Pr\{Z_3=k-1-j\}
        \,\mathrm{d}s_2\right\}\mathrm{d}s_1\\
        =&o(1).
	\end{aligned}
\end{equation*}
The final estimate follows from Propositions~\ref{pro:Explicit-Form} and~\ref{proposition1}.  	
\end{proof}

\begin{claim}\label{claim:I-3}
$I_3\to0$ as $n\to\infty$.
\end{claim}
\begin{proof}
{Recall that, for a non-closed curve, $\Omega^*$ consists of the points on $\Omega$ whose
arc-length distance to the nearer endpoint is at most $3r$.
If $\Omega$ is closed, set $\Omega^*=\emptyset$.
For $x,y\in\Omega\setminus\Omega^*$ in the domain of $I_3$,
consider the intervals or circular arcs of radius $r$ centered at
their arc-length parameters. On $[0,1]$, neither interval is truncated
at an endpoint. For $r<\frac{1}{4}$, both sets have length $2r$
and overlap in length at most $r$, since $\Len(x,y)\geq\|x-y\|>r$.}
	By the chord--arc inequality, their images lie in $B(x,r)$
	and $B(y,r)$, respectively. Hence
	\[
	|(B(x,r)\cup B(y,r))\cap\Omega|\geq3r.
	\]
	For the remaining pairs, at least one point lies in $\Omega^*$,
	which has length at most $6r$. The other lies within Euclidean
	distance $3r$ of that point, so Lemma~\ref{lem:B(x,r)-Omega}
	bounds the measure of these pairs by $2(6r)(3C^*r)=O(r^2)$.
	For such pairs, the same lemma gives a lower bound of $r$
	on the length of the union.
	Since this union contains at most $2k$ Poisson points
	on the event in the integrand of $I_3$, we obtain
	\[
	I_3\leq C_k(nr)^{2k}
	\bigl(n^2r^2e^{-nr}+n^2re^{-3nr}\bigr)=o(1).
	\]
\end{proof}

Since $J_1+J_2=I_1+I_2+I_3\to0$ and
$\mathbb E[W'_{k,n}(r_n)]\to e^{-c}$,
Lemma~\ref{lem:Poisson-approximation}, together with
\eqref{eq:poisson-low-degree-absence} and
\eqref{eq:poisson-total-count-tail}, gives
\[
\begin{aligned}
	&\Pr\{\rho(\mathcal P_n;\delta\geq k+1)\leq r_n\}\\
	=&\Pr\{W'_{k,n}(r_n)=0\}+o(1)
	\to\exp(-e^{-c}),
\end{aligned}
\]
which proves~\eqref{eq:concusion-1-Poisson}.

We now apply the standard de-Poissonization argument
used in the proof of Theorem~8.1 in~\cite{Penrose-RGG-book}.
The required neighborhood-length and low-degree estimates
follow from Lemma~\ref{lem:B(x,r)-Omega} and the expectation
estimates preceding~\eqref{eq:poisson-low-degree-absence}.
We therefore omit the details and conclude that
\[
\lim_{n\to\infty}
\Pr\{\rho(\chi_n;\delta\geq k+1)\leq r_n\}
=\exp(-e^{-c}),
\]
which completes the proof of Proposition~\ref{pro:conclusion-1}.

\section{Proof of Proposition~\ref{pro:conclusion-2}}\label{sec:Pro-3}

In this section, we prove Proposition~\ref{pro:conclusion-2}.
Since $\Omega$ has unit length and sampling is uniform with respect
to arc-length measure, the sampled arc-length parameters are independent
and uniform on $[0,1]$ when $\Omega$ is non-closed, and on a circle
of unit length when $\Omega$ is closed. We first study vertex connectivity
in the corresponding parameter graphs, whose edges are determined by
interval distance or the shorter circular arc length.

For fixed $k$, $(k+1)$-connectivity is characterized by the spacings
remaining after any deletion of at most $k$ sampled vertices.
On the interval, this criterion reduces to a bound on the maximal
$(k+1)$-order spacing. On the circle, for sufficiently small connection
radii, disconnection occurs precisely when at least two remaining
elementary spacings exceed the connection radius. We therefore combine
extreme-spacing limits with estimates for the numbers and overlaps of
large circular spacings to derive the connectivity limits in the two
parameter models. Chord--arc comparisons then transfer these limits
to the Euclidean graph on a $C^2$-smooth curve $\Omega$. Finally, for
piecewise $C^2$-smooth $\Omega$, we localize the relevant gaps away
from the finitely many non-smooth points and establish the same transfer.

\subsection{Spacing Criteria for Vertex Connectivity}
{Write $x_i=\mathbf u(\tau_i)$ for the sampled points in $\chi_n$.
Let $H_n(r)$ be the graph on their arc-length parameters.
On the interval $[0,1]$, two distinct vertices $\tau_i,\tau_j$
are adjacent if and only if $|\tau_i-\tau_j|\leq r$.
On the parameter circle, represented by $[0,1)$ with $0$ and $1$
identified, two distinct vertices are adjacent if and only if
$\min\{|\tau_i-\tau_j|,1-|\tau_i-\tau_j|\}\leq r$.}
Similarly, let
$G_n(r)=G(\chi_n,r)$ be the Euclidean graph, in which
two distinct vertices $x_i$ and $x_j$ are adjacent if
and only if $\|x_i-x_j\|\leq r$.
Their vertex connectivities are denoted by
$\kappa(H_n(r))$ and $\kappa(G_n(r))$, respectively.

Since the Euclidean distance between two points does not
exceed the length of the connecting subarc~\cite{do2016differential}, we have
\[
\|x_i-x_j\|\leq\Len(x_i,x_j).
\]
{Here $\Len(x_i,x_j)=|\tau_i-\tau_j|$ on the interval and is the shorter arc length on the circle.}
Thus, every edge of $H_n(r)$ is also an edge of $G_n(r)$
under the correspondence $x_i=\mathbf u(\tau_i)$, so that
\begin{equation}\label{eq:arc-graph-inclusion}
	H_n(r)\subseteq G_n(r).
\end{equation}

Let $k\geq0$ be an integer and $n\geq k+2$.
Either graph has vertex connectivity at least $k+1$
if and only if it remains connected after the deletion
of any set of at most $k$ vertices.
The sampled parameters are almost surely distinct.

\begin{lemma}\label{lem:spacing-connectivity}
	Assume that the sampled arc-length parameters are distinct.
	Then the vertex connectivity of $H_n(r)$ admits the following
	characterizations.
	\begin{enumerate}[label=(\roman*)]
\item On the interval, order the parameters as $\tau_1<\cdots<\tau_n$ and define
\[
N_n^{(k+1)}
:=\max_{1\leq i\leq n-k-1}
(\tau_{i+k+1}-\tau_i).
\]
Then
\begin{equation}\label{eq:spacing-connectivity}
	\kappa(H_n(r))\geq k+1
	\Longleftrightarrow
	N_n^{(k+1)}\leq r.
\end{equation}
		
		\item On the circle of unit circumference, for $0<r<\frac{1}{2}$,
		$H_n(r)$ is $(k+1)$-connected if and only if, after deleting
		any set of at most $k$ vertices, at most one of the resulting
		elementary circular spacings exceeds $r$. These spacings
		are the clockwise arc lengths between consecutive surviving
		vertices, including the wrap-around spacing.
	\end{enumerate}
\end{lemma}
\begin{proof}
On the interval, if $\tau_{i+k+1}-\tau_i>r$ for some $i$,
deleting the $k$ intermediate vertices
$\tau_{i+1},\ldots,\tau_{i+k}$ leaves two nonempty
sets of vertices separated by a distance greater than $r$.
Hence, the remaining graph is disconnected.

Conversely, suppose that $N_n^{(k+1)}\leq r$ and
delete any set of at most $k$ vertices.
Any two consecutive surviving vertices are separated
by at most $k+1$ original elementary spacings.
Since $n-1\geq k+1$, these spacings can be included
in a block of exactly $k+1$ consecutive spacings
of total length at most $N_n^{(k+1)}\leq r$.
Thus, consecutive surviving vertices are adjacent
and form a spanning path.
This proves~\eqref{eq:spacing-connectivity}.
	
	On the circle, consider the configuration remaining after
	any deletion of at most $k$ vertices; at least two vertices
	remain because $n\geq k+2$. If at most one elementary
	circular spacing exceeds $r$, the edges across the other
	spacings contain a spanning path. Conversely, if at least
	two elementary circular spacings exceed $r$, the surviving
	vertices between two successive such gaps form a nonempty
	proper subset. Both circular routes from this subset to its
	complement cross a gap longer than $r$, so no edge joins
	the two sets. The remaining graph is therefore disconnected.
	Applying this criterion to every allowed deletion proves
	the circle characterization.
\end{proof}

The preceding characterization highlights the distinction between
the interval and the circle. For $0\leq j\leq n-2$, a
$(j+1)$-order spacing between sampled endpoints contains exactly
$j$ sampled points in its interior. Deleting these points while
retaining both endpoints creates an elementary gap in the surviving
sample. On the interval, such a gap longer than $r$ disconnects
the remaining graph, whereas on the circle at least two such gaps
are required. Consequently, the maximal $(k+1)$-order circular
spacing does not, in general, characterize the
$(k+1)$-connectivity threshold.

\subsection{Auxiliary Results on Circular Spacings}

{To study the interval statistic $N_n^{(k+1)}$, we join the endpoints of $[0,1]$ and}
view the sampled parameters as independent uniform points on a
circle of unit circumference. The spacings in the definition of
$N_n^{(k+1)}$ are precisely the circular spacings of order $k+1$
that do not cross the point where the endpoints are joined.
{For a closed curve, the sample parameters already lie on the unit circle.}

Let $\Delta_1,\ldots,\Delta_n$ denote the successive elementary
circular spacings in clockwise order, with indices interpreted
cyclically. For a fixed integer $q\geq1$ and $n>q$, the circular
spacing of order $q$ starting at the $i$th sample point is
$\sum_{j=0}^{q-1}\Delta_{i+j}$. Define the maximal such spacing by
\[
M_n^{(q)}:=\max_{1\leq i\leq n}\sum_{j=0}^{q-1}\Delta_{i+j}.
\]
For $r>0$, let $Z_n^{(q)}(r)$ count the spacings of this order
that exceed $r$, i.e.,
\[
Z_n^{(q)}(r):=\sum_{i=1}^{n}\mathbf{1}\!\left\{
\sum_{j=0}^{q-1}\Delta_{i+j}>r\right\},
\]
where $\mathbf{1}\{\cdot\}$ denotes the indicator function.
Both statistics are invariant under cyclic relabeling.
For $d\in\mathbb R$, define the spacing threshold
\begin{equation}\label{eq:spacing-radius-normalization}
a_{n,q}(d):=\frac{\log n+(q-1)\log\log n+d-\log((q-1)!)}{n}.
\end{equation}
By~\eqref{eq:Theorem-radius}, $a_{n,k+1}(c)=2r_n$.

\begin{lemma}[Holst~\cite{holst1980multiple}]\label{lem:holst_circle}
For any fixed integer $q\geq1$ and $d\in\mathbb R$,
\[
\lim_{n\to\infty}\Pr\{M_n^{(q)}\leq a_{n,q}(d)\}=\exp(-e^{-d}).
\]
In particular, $M_n^{(q)}=O_p\!\left(\frac{\log n}{n}\right)$.
\end{lemma}

The closed-curve connectivity argument also needs counts of large
spacings, rather than only their maximum. The required results are collected in the following lemma.

\begin{lemma}\label{lem:spacing-counts}
	Fix an integer $q\geq1$ and $d\in\mathbb{R}$, and set
	$r=a_{n,q}(d)$. As $n\to\infty$,
	\begin{equation}\label{eq:spacing-poisson}
		Z_n^{(q)}(r)\xrightarrow{\mathcal D}\operatorname{Poisson}(e^{-d}),
		\quad
		\mathbb{E}[Z_n^{(q)}(r)]\to e^{-d},
	\end{equation}
	where $\xrightarrow{\mathcal D}$ denotes convergence in distribution
	and $\operatorname{Poisson}(\lambda)$ denotes the Poisson distribution
	with mean $\lambda$.
	With probability tending to one, no two $q$-order spacings longer
	than $r$ share an elementary spacing. If $q\geq2$, then
	\[
		\Pr\{M_n^{(q-1)}>r\}\to 0.
	\]
	Moreover, in every fixed circular arc of positive length, the
	number of $(q+1)$-order spacings lying wholly in that arc and
	exceeding $r$ tends to infinity in probability.
	These conclusions remain valid with $r=a_{n,q}(d_n)$ for every
	deterministic sequence $d_n\to d$.
\end{lemma}
\begin{proof}
	See Appendix~\ref{app:spacing-counts}.
\end{proof}

\subsection{Case of non-closed $C^2$-smooth $\Omega$}\label{subsec:smooth-nonclosed}

{Suppose that $\Omega$ is non-closed and $C^2$-smooth. Recall that}
$\tau_1<\cdots<\tau_n$ are the ordered arc-length parameters of
the sample points. Set $\tau_0=0$ and $\tau_{n+1}=1$, and define
\[
D_i:=\tau_{i+1}-\tau_i,\quad i=0,\ldots,n.
\]
The maximal spacing of order $k+1$ with both endpoints in the sample is
\[
N_n^{(k+1)}=\max_{1\leq i\leq n-k-1}\sum_{j=0}^kD_{i+j}.
\]

On the circle, the endpoints $0$ and $1$ correspond to the same
point $O$. The spacings in the definition of $N_n^{(k+1)}$ coincide
with the circular spacings of order $k+1$ that do not cross $O$.
The remaining $k+1$ circular spacings of order
$k+1$ cross $O$. Since $D_n$ and $D_0$ form a single elementary
circular spacing, each spacing crossing $O$ is the sum of $k+2$
elementary interval spacings. Their maximum is given by
\begin{equation}\label{eq:crossing_max}
	\widetilde M_n^{(k+1)}
	:=
	\max_{0\leq\ell\leq k}
	\left\{\sum_{j=n-\ell}^nD_j+
	\sum_{j=0}^{k-\ell}D_j\right\}.
\end{equation}
Therefore, the maximal $(k+1)$-order arc-length spacing on
the associated circle satisfies
\[
M_n^{(k+1)}
=
\max\{N_n^{(k+1)},\widetilde{M}_n^{(k+1)}\}.
\]

\begin{lemma}\label{lem:circle_nonclosed}
	The maximal arc-length spacing $N_n^{(k+1)}$ on $\Omega$ and the associated circular
	maximum $M_n^{(k+1)}$ satisfy
	$$\lim_{n\to\infty}\Pr\{N_n^{(k+1)}=M_n^{(k+1)}\}=1.$$
\end{lemma}
\begin{proof}
	The uniform-spacing representation~\cite{david2004order} gives
	\[
		(D_0,\ldots,D_n)\sim\operatorname{Dir}(1,\ldots,1).
	\]
	Each sum in \eqref{eq:crossing_max} contains $k+2$ distinct
	components, so its distribution is
	$\operatorname{Beta}(k+2,n-k-1)$ and its expectation is
	$\frac{k+2}{n+1}$. Choose $\alpha_n\to\infty$ with
	$\alpha_n=o(\log n)$. The union bound and Markov's inequality~\cite{blitzstein2019introduction} give
	\begin{equation}\label{eq:non-closed-1}
		\Pr\{\widetilde M_n^{(k+1)}\geq \frac{\alpha_n}{n}\}
		\leq\frac{n(k+1)(k+2)}{(n+1)\alpha_n}\to 0.
	\end{equation}
Since $\alpha_n=o(\log n)$, for each fixed $d\in\mathbb R$
we have $\frac{\alpha_n}{n}<a_{n,k+1}(d)$ for all sufficiently
large $n$. Lemma~\ref{lem:holst_circle} therefore gives
\[
\limsup_{n\to\infty}
\Pr\!\left\{M_n^{(k+1)}\leq\frac{\alpha_n}{n}\right\}
\leq\exp(-e^{-d}).
\]
Since the left-hand side is independent of $d$ and
the above bound holds for every fixed $d\in\mathbb R$,
letting $d\to-\infty$ yields
\begin{equation}\label{eq:non-closed-2}
	\Pr\{M_n^{(k+1)}\leq\frac{\alpha_n}{n}\}\to0.
\end{equation}
Since $M_n^{(k+1)}=\max\{N_n^{(k+1)},\widetilde M_n^{(k+1)}\}$,
the two maxima $N_n^{(k+1)}$ and $M_n^{(k+1)}$ can differ only
if $\widetilde M_n^{(k+1)}=M_n^{(k+1)}$. Hence
\[
\begin{aligned}
&\bigl\{N_n^{(k+1)}\neq M_n^{(k+1)}\bigr\}\\
\subseteq&
\left\{\widetilde M_n^{(k+1)}\geq\frac{\alpha_n}{n}\right\}
\cup\left\{M_n^{(k+1)}\leq\frac{\alpha_n}{n}\right\}.
\end{aligned}
\]
By the union bound and~\eqref{eq:non-closed-1}--\eqref{eq:non-closed-2},
\[
\begin{aligned}
&\Pr\{N_n^{(k+1)}\neq M_n^{(k+1)}\}\\
\leq&
\Pr\!\left\{\widetilde M_n^{(k+1)}\geq\frac{\alpha_n}{n}\right\}
+\Pr\!\left\{M_n^{(k+1)}\leq\frac{\alpha_n}{n}\right\}
\to0.
\end{aligned}
\]
This proves the lemma.
\end{proof}

Lemmas~\ref{lem:holst_circle} and~\ref{lem:circle_nonclosed}, together
with the interval criterion in~\eqref{eq:spacing-connectivity},
now yield
\begin{equation*}
	\begin{aligned}
		&\lim_{n\to\infty}\Pr\{\kappa(H_n(a_{n,k+1}(d)))\geq k+1\}\\
		=&\lim_{n\to\infty}\Pr\{N_n^{(k+1)}\leq a_{n,k+1}(d)\}
		=\exp(-e^{-d}).
	\end{aligned}
\end{equation*}
Since $a_{n,k+1}(d)$ is increasing in $d$ and the limiting
distribution function is continuous, the same limit holds when
$d$ is replaced by any deterministic sequence $d_n\to d$.

We now transfer this limit to the Euclidean graph $G_n(r)$.
{The following comparison applies to both non-closed and closed
$C^2$-smooth $\Omega$ and will also be used in
Subsection~\ref{subsec:smooth-closed}.}
For $\tau,\tau'\in[0,1]$, let $h=|\tau-\tau'|$.
{For closed $\Omega$, take $h=\min\{|\tau-\tau'|,1-|\tau-\tau'|\}$ and use the periodic parametrization.}
By~\eqref{eq: arc=Euclidian} and the uniform curvature
bound on $\Omega$, there exist
constants $C_0,h_0>0$ such that
\begin{equation}\label{eq:connectivity-chord-arc}
0\leq h-\|\mathbf u(\tau)-\mathbf u(\tau')\|\leq C_0h^2
\quad(0\leq h<h_0).
\end{equation}
For sufficiently small $r$, if $\|\mathbf u(\tau)-\mathbf u(\tau')\|\leq r$,
then~\eqref{eq:corner-local-separation} gives $h\leq L_\Omega r<h_0$.
It follows from~\eqref{eq:connectivity-chord-arc} that
\[
h\leq\|\mathbf u(\tau)-\mathbf u(\tau')\|+C_0h^2
\leq r+C_0L_\Omega^2r^2.
\]
Thus, with $C=C_0L_\Omega^2$, we obtain from~\eqref{eq:arc-graph-inclusion}
\begin{equation}\label{eq:connectivity-graph-sandwich}
H_n(r)\subseteq G_n(r)\subseteq H_n(r+Cr^2).
\end{equation}

{Set $r=a_{n,k+1}(c)=2r_n=R_{n,c}$. By~\eqref{eq:spacing-radius-normalization},}
\[
r+Cr^2=a_{n,k+1}(c+nCr^2),\quad
nCr^2=O\!\left(\frac{(\log n)^2}{n}\right)\to0.
\]
Since adding edges cannot decrease vertex connectivity,
\eqref{eq:connectivity-graph-sandwich} yields
\[
\begin{aligned}
\Pr\{\kappa(H_n(r))\geq k+1\}
\leq&\Pr\{\kappa(G_n(r))\geq k+1\}\\
\leq&\Pr\{\kappa(H_n(r+Cr^2))\geq k+1\}.
\end{aligned}
\]
Both bounds converge to $\exp(-e^{-c})$ since $c+nCr^2\to c$.
Hence
\[
\lim_{n\to\infty}
\Pr\{\rho(\chi_n;\kappa\geq k+1)\leq 2r_n\}=\exp(-e^{-c}).
\]
This completes the proof of Proposition~\ref{pro:conclusion-2}
{for non-closed $C^2$-smooth $\Omega$.}

\subsection{Case of closed $C^2$-smooth $\Omega$}
\label{subsec:smooth-closed}
{
Suppose that $\Omega$ is a closed $C^2$-smooth curve of unit length. Let $p=\lfloor \frac{k}{2}\rfloor$, $q=p+1$,
and $r=a_{n,q}(d)$. Recall that $Z_n^{(q)}(r)$ counts the
$q$-order circular spacings exceeding $r$. A spacing or gap
is called long if its length exceeds $r$. Deleting $j$ consecutive sampled vertices between two
vertices merges $j+1$ original elementary spacings into one gap.
Thus, each gap in the remaining configuration is an original
$(j+1)$-order spacing, where $j$ is the number of deleted vertices
in its interior. By Lemma~\ref{lem:spacing-connectivity}, the
remaining graph is disconnected if and only if it contains
at least two long gaps.

By Lemma~\ref{lem:spacing-counts}, with probability tending to one,
no two long $(p+1)$-order spacings share an elementary spacing.
Moreover, if $p\geq1$, no
$p$-order spacing in the original sample is long. This statement
concerns the sample spacings and does not assume that the graph
is connected. On this event, every long gap created by deleting
vertices requires at least $p$ deleted vertices in its interior.
Indeed, a gap containing fewer than $p$ deleted vertices would
be a spacing of order at most $p$, which could be extended to
a long $p$-order spacing, a contradiction. For $p=0$, this lower
bound holds trivially.
Let $\mathcal E_n$ be the event that no two long $(p+1)$-order
spacings in the original sample share an elementary spacing and,
when $p\geq1$, no $p$-order spacing in that sample is long.
By Lemma~\ref{lem:spacing-counts} and the union bound,
{$\Pr\{\mathcal E_n\}\to1$.}

Suppose first that $k=2p$, and work on the event $\mathcal E_n$.
If deleting at most $2p$ vertices
disconnects the graph, the remaining configuration contains
two long gaps. Their interiors are disjoint, and each contains
at least $p$ deleted vertices. Hence, each contains exactly
$p$ deleted vertices and is an original $(p+1)$-order spacing.
Thus, disconnection requires $Z_n^{(p+1)}(r)\geq2$.
Conversely, if $Z_n^{(p+1)}(r)\geq2$, choose two long
$(p+1)$-order spacings. They share no elementary spacing, so
deleting their $2p$ internal vertices creates two long
gaps. All their endpoints survive, including any shared endpoint.
The remaining graph is therefore disconnected. For $p=0$,
no deletion is needed, and this is the ordinary connectivity
criterion on the circle.

Consequently, with probability tending to one,
\[
\kappa(H_n(r))\geq2p+1
\,\,\Longleftrightarrow\,\,
Z_n^{(p+1)}(r)\leq1.
\]
Hence, as $n\to\infty$,
\[
	\Pr\{\kappa(H_n(r))\geq2p+1\}
	=
	\Pr\{Z_n^{(p+1)}(r)\leq1\}+o(1).
\]
Indeed, the symmetric difference between the two events is
{contained in the complement of $\mathcal E_n$.}
By the Poisson limit in Lemma~\ref{lem:spacing-counts},
\begin{equation}\label{eq:closed-even-k}
	\begin{aligned}
		&\lim_{n\to\infty}
		\Pr\{\kappa(H_n(r))\geq2p+1\}\\
		=&
		\lim_{n\to\infty}
		\Pr\{Z_n^{(p+1)}(r)=0\}+
		\lim_{n\to\infty}
		\Pr\{Z_n^{(p+1)}(r)=1\}\\
		=&
		\exp(-e^{-d})+e^{-d}\exp(-e^{-d})\\
		=&
		\exp(-e^{-d})(1+e^{-d}).
	\end{aligned}
\end{equation}

Now suppose that $k=2p+1$. If $Z_n^{(p+1)}(r)=0$, every long
gap requires at least $p+1$ deleted vertices, by the same
extension argument. Two long gaps would therefore require
at least $2p+2$ deletions. Hence, deleting at most $2p+1$
vertices cannot disconnect the graph, and
$\kappa(H_n(r))\geq2p+2$.
Conversely, suppose that $Z_n^{(p+1)}(r)\geq1$, and choose
a long $(p+1)$-order spacing. By the fixed-arc assertion of
Lemma~\ref{lem:spacing-counts}, the number of long $(p+2)$-order
spacings lying wholly in any fixed arc of positive length tends
to infinity in probability. {Since $Z_n^{(p+2)}(r)$
counts all long $(p+2)$-order spacings on the circle, it is at least
the number lying wholly within any fixed arc of positive length.
Consequently, $Z_n^{(p+2)}(r)$ tends to infinity in probability,
and the event}
\[
\mathcal F_n:=\{Z_n^{(p+2)}(r)>2p+2\}
\]
satisfies
{$\Pr\{\mathcal F_n\}\to1$.} At most $2p+2$ starting indices of
$(p+2)$-order spacings yield a spacing sharing an elementary
spacing with the chosen $(p+1)$-order spacing. This bound is
deterministic and does not depend on which first spacing is chosen.
Thus, on $\mathcal F_n$, a long $(p+2)$-order spacing sharing no
elementary spacing with the first can be selected, even if the
first spacing is selected using the entire sample. No independence
assumptions are needed for this selection. The two spacings have
disjoint interiors. Deleting the $p$ internal vertices of the first
and the $p+1$ internal vertices of the second creates two long gaps,
while all their endpoints survive, including any shared endpoint.
These $2p+1$ deletions disconnect the graph.

Consequently, with probability tending to one,
\[
\kappa(H_n(r))\geq2p+2
\,\,\Longleftrightarrow\,\,
Z_n^{(p+1)}(r)=0.
\]
Hence, as $n\to\infty$,
\[
\Pr\{\kappa(H_n(r))\geq2p+2\}
=
\Pr\{Z_n^{(p+1)}(r)=0\}+o(1).
\]
Here the absolute difference of the two probabilities is at most
{$1-\Pr\{\mathcal F_n\}=o(1)$}: the implication from $Z_n^{(p+1)}(r)=0$
to connectivity holds for every configuration of distinct points.
By the Poisson limit in Lemma~\ref{lem:spacing-counts},
\begin{equation}\label{eq:closed-odd-k}
	\begin{aligned}
		&\lim_{n\to\infty}
		\Pr\{\kappa(H_n(r))\geq2p+2\}\\
		=&
		\lim_{n\to\infty}
		\Pr\{Z_n^{(p+1)}(r)=0\}
		=\exp(-e^{-d}).
	\end{aligned}
\end{equation}

Combining the even and odd cases \eqref{eq:closed-even-k} and \eqref{eq:closed-odd-k}, we obtain
\begin{equation}\label{eq:closed-natural-limit}
	\begin{aligned}
		\lim_{n\to\infty}
		\Pr\{\kappa(H_n(a_{n,p+1}(d)))\geq k+1\}
		=
		\begin{cases}
			\exp(-e^{-d})(1+e^{-d}), & k\text{ even},\\
			\exp(-e^{-d}), & k\text{ odd}.
		\end{cases}
	\end{aligned}
\end{equation}
The same argument and limiting result remain valid when $d_n\to d$.

The graph inclusions in \eqref{eq:connectivity-graph-sandwich}
also hold for closed $C^2$-smooth $\Omega$, as established in
Subsection~\ref{subsec:smooth-nonclosed} using the periodic
unit-speed parametrization. At $r=a_{n,p+1}(d)$, we have
$r+Cr^2=a_{n,p+1}(d+nCr^2)$ with $nCr^2\to0$.
Thus, monotonicity of vertex connectivity and the stability of
\eqref{eq:closed-natural-limit} under $d_n\to d$ give the same
limiting probabilities for $G_n(r)$.
Taking $d=d_k(c)$ yields $r=R_{n,c}$; by
\eqref{eq:lambda-c} and \eqref{eq:connectivity-shift}, both parity
cases therefore give
\[
 \lim_{n\to\infty}
 \Pr\{\rho(\chi_n;\kappa\geq k+1)\leq R_{n,c}\}=\exp(-e^{-c}).
\]
This proves Proposition~\ref{pro:conclusion-2} for closed
$C^2$-smooth $\Omega$.
}

\subsection{Case of piecewise $C^2$-smooth $\Omega$}

Suppose that $\Omega$ is piecewise $C^2$-smooth and satisfies the
assumptions of Theorem~\ref{thm:Main1D}. {For fixed $q\geq1$ and $d\in\mathbb R$, set $r=a_{n,q}(d)$.} Near a non-smooth point, the upper inclusion
in~\eqref{eq:connectivity-graph-sandwich} may fail. We show that
{one sufficiently long gap away from these points disconnects the graph on the interval, whereas two such gaps suffice on the circle. We then estimate the probability that a long spacing meets a neighborhood of a non-smooth point.}

Let $\Sigma$ consist of the arc-length parameters of the non-smooth
{points of $\Omega$ and, when present, its two endpoint parameters $0$ and $1$.}
On the associated circle, $0$ and $1$ correspond to the same point
$O$. Let $\mathcal V_\varrho$ be the union of the circular
$\varrho$-neighborhoods of the points in $\Sigma$.
Since $\Sigma$ is finite, $|\mathcal V_\varrho|=O(\varrho)$.

By~\eqref{eq:corner-local-separation}, for sufficiently small $r$,
every edge of $G_n(r)$ has endpoints $x,y$ satisfying
$\Len(x,y)\leq L_\Omega r$. Since there are finitely many smooth
branches, the constants in~\eqref{eq:connectivity-chord-arc}
can be chosen uniformly over all branches.
As in the smooth case, set
\[
r^+:=r+Cr^2,\quad C=C_0L_\Omega^2.
\]
If the subarc $\Omega|_{x,y}$ lies on a single smooth branch,
then $\Len(x,y)\leq r^+$.

Fix $\varrho>0$ and take $n$ sufficiently large that
$L_\Omega r<\varrho$. Suppose that after deleting at most $k$
vertices, two consecutive surviving vertices delimit a gap
of length greater than $r^+$ lying entirely outside
$\mathcal V_\varrho$. {Suppose an edge joins surviving vertices $x,y$ whose shortest connecting subarc $\Omega|_{x,y}$ contains the entire gap.} Hence
\[
r^+<\Len(x,y)\leq L_\Omega r<\varrho.
\]
Let $z$ be any point on the subarc corresponding to the gap.
Since the gap lies outside $\mathcal V_\varrho$, we have
$\Len(z,A)\geq\varrho$ for every non-smooth point $A$.
If $\Omega|_{x,y}$ contained such a point $A$, then
\[
\Len(z,A)\leq\Len(x,y)<\varrho.
\]
Thus $\Omega|_{x,y}$ lies on a single smooth branch, and the
bound $\Len(x,y)\leq r^+$ contradicts the length of the gap.
{On the interval, every subarc joining vertices on opposite sides contains this gap. On the circle, two such gaps separate the surviving vertices into two nonempty sets. Both circular routes between vertices in different sets cross one of these gaps, so the shorter route does as well. In either case, the remaining graph is disconnected.}

We next estimate the probability that a circular spacing of order
$q$ exceeding $r^+$ intersects $\mathcal V_\varrho$.
Number the elementary circular spacings so that $\Delta_i$ starts
at $\tau_i$, with indices interpreted cyclically.
For any deterministic measurable subset $\mathcal S$ of the circle,
rotational invariance gives
\begin{equation}\label{eq:localized-exceedances}
\begin{aligned}
\mathbb E\!\left[\sum_{i=1}^{n}\mathbf{1}\!\left\{
\tau_i\in\mathcal S,\;\sum_{j=0}^{q-1}\Delta_{i+j}>r^+
\right\}\right]
=|\mathcal S|\,\mathbb E[Z_n^{(q)}(r^+)].
\end{aligned}
\end{equation}
Indeed, conditional on the sample, an independent uniform rotation
preserves all spacing lengths and moves the starting point of each
such spacing into $\mathcal S$ with probability $|\mathcal S|$.
Averaging over the rotation gives~\eqref{eq:localized-exceedances}
since the rotated sample has the original distribution.

By~\eqref{eq:spacing-radius-normalization},
\[
r^+=a_{n,q}({d}+nCr^2),\quad nCr^2\to0.
\]
Lemma~\ref{lem:spacing-counts} therefore gives
$\mathbb E[Z_n^{(q)}(r^+)]\to e^{-{d}}$.
A spacing of order $q$ exceeding $r^+$ starts in
$\mathcal V_{2\varrho}$ if and only if the count in
\eqref{eq:localized-exceedances} with
$\mathcal S=\mathcal V_{2\varrho}$ is at least one.
By Markov's inequality~\cite{blitzstein2019introduction}
and~\eqref{eq:localized-exceedances},
\[
\begin{aligned}
\Pr\!\left\{\exists\,i:\;
\tau_i\in\mathcal V_{2\varrho},\;
\sum_{j=0}^{q-1}\Delta_{i+j}>r^+\right\}
\leq\mathbb E\!\left[\sum_{i=1}^{n}\mathbf{1}\!\left\{
\tau_i\in\mathcal V_{2\varrho},\;
\sum_{j=0}^{q-1}\Delta_{i+j}>r^+
\right\}\right]
=|\mathcal V_{2\varrho}|\,\mathbb E[Z_n^{(q)}(r^+)]
=O(\varrho).
\end{aligned}
\]
Moreover, Lemma~\ref{lem:holst_circle} gives
$M_n^{(q)}=O_p\!\left(\frac{\log n}{n}\right)$, so
$\Pr\{M_n^{(q)}\geq\varrho\}\to0$ for each fixed $\varrho>0$.
Thus, except on an event of probability $O(\varrho)+o(1)$,
every circular spacing of order $q$ exceeding $r^+$ starts
outside $\mathcal V_{2\varrho}$ and has length less than $\varrho$.
Every point of such a spacing is within circular distance
$\varrho$ of its starting point, so the entire spacing lies
outside $\mathcal V_\varrho$. The constant in $O(\varrho)$ is
independent of $\varrho$ for sufficiently small $\varrho$.

{For non-closed $\Omega$, take $q=k+1$ and $d=c$, so $r=2r_n=R_{n,c}$.}
Since $O\in\mathcal V_\varrho$, each such spacing corresponds to
an interval spacing with both endpoints in the sample. Deleting
its $k$ interior vertices leaves a gap that disconnects the graph
by the preceding geometric argument. Hence, using
\eqref{eq:arc-graph-inclusion} for the lower bound, we obtain
\[
\begin{aligned}
\Pr\{\kappa(H_n(r))\geq k+1\}
\leq&\Pr\{\kappa(G_n(r))\geq k+1\}\\
\leq&\Pr\{Z_n^{(q)}(r^+)=0\}+O(\varrho)+o(1).
\end{aligned}
\]
Since $c+nCr^2\to c$, Lemma~\ref{lem:holst_circle} and
monotonicity in the threshold give
\[
\Pr\{Z_n^{(q)}(r^+)=0\}
=\Pr\{M_n^{(q)}\leq r^+\}\to\exp(-e^{-c}).
\]
The lower bound converges to the same limit by the result for
$H_n(r)$ in Section~\ref{subsec:smooth-nonclosed}.
Letting $n\to\infty$ first and then $\varrho\to0$, we conclude that
\[
\lim_{n\to\infty}
\Pr\{\rho(\chi_n;\kappa\geq k+1)\leq 2r_n\}
=\exp(-e^{-c}).
\]

When $\Omega$ is closed, take $q=p+1$, where $p=\lfloor \frac{k}{2}\rfloor$.
If $k=2p$, two nonoverlapping $q$-order exceedances outside
$\mathcal{V}_\varrho$ give a Euclidean vertex cut of size $2p$. Hence
\begin{equation*}
	\begin{aligned}
		&\Pr\{\kappa(G_n(r))\geq2p+1\}\\
		\leq&\Pr\{Z_n^{(p+1)}(r^+)\leq1\}+O(\varrho)+o(1).
	\end{aligned}
\end{equation*}
The $o(1)$ term also accounts for the probability that two
$(p+1)$-order circular spacings exceeding $r^+$ share an
elementary spacing. This probability tends to zero by
Lemma~\ref{lem:spacing-counts}, since $r^+=a_{n,p+1}(d+nCr^2)$ and $nCr^2\to0$.
If $k=2p+1$, choose a fixed smooth parameter arc of positive
length outside $\mathcal{V}_\varrho$, which is possible for sufficiently
small $\varrho$. Applying Lemma~\ref{lem:spacing-counts} with
$d_n=d+nCr^2\to d$ shows that the number of $(p+2)$-order spacings
in this arc exceeding $r^+$ tends to infinity in probability.
One of them has disjoint elementary support from any specified
$(p+1)$-order exceedance. The sampled vertices in their interiors form a Euclidean
vertex cut of size $2p+1$. Therefore,
\begin{equation*}
	\begin{aligned}
		&\Pr\{\kappa(G_n(r))\geq2p+2\}\\
		\leq&\Pr\{Z_n^{(p+1)}(r^+)=0\}+O(\varrho)+o(1).
	\end{aligned}
\end{equation*}
By \eqref{eq:arc-graph-inclusion} and monotonicity of vertex
connectivity under edge addition,
\[
	\Pr\{\kappa(G_n(r))\geq k+1\}
	\geq
	\Pr\{\kappa(H_n(r))\geq k+1\}.
\]
The right-hand side has the limit given in
\eqref{eq:closed-natural-limit}, since the distribution of
the sampled arc-length parameters is unaffected by the
non-smooth points of $\Omega$.
Letting $n\to\infty$ and then $\varrho\downarrow0$ proves that
the natural limits in \eqref{eq:closed-natural-limit} hold for
the Euclidean graph on the piecewise $C^2$-smooth closed curve $\Omega$ as well.

{It remains to substitute $d=d_k(c)$ into the closed-curve limit, with $r=a_{n,p+1}(d_k(c))=R_{n,c}$.}
If $k$ is odd, then $d_k(c)=c$, and the same limit follows.
If $k$ is even, \eqref{eq:lambda-c} and
\eqref{eq:connectivity-shift} yield
\[
\exp(-e^{-d_k(c)})(1+e^{-d_k(c)})
=
e^{-\lambda_c}(1+\lambda_c)
=
\exp(-e^{-c}).
\]
Therefore, for every curve $\Omega$ satisfying the assumptions
of Theorem~\ref{thm:Main1D},
\[
\lim_{n\to\infty}
\Pr\{\rho(\chi_n;\kappa\geq k+1)\leq R_{n,c}\}
=
\exp(-e^{-c}).
\]
This completes the proof of Proposition~\ref{pro:conclusion-2}.

\section{Simulation and Validation}

This section examines the finite-sample behavior of the minimum-degree
and vertex-connectivity probabilities under the ideal geometric model
(IGM) and a realistic channel model (RCM). The IGM experiments use the
radii in Theorem~\ref{thm:Main1D}, including the distinct connectivity
calibrations for non-closed and closed curves. The RCM experiments
examine how random channel conditions affect these probabilities.

\subsection{Channel model}

The channel model adopted in the simulations consists of three components: large-scale path loss, log-normal shadowing, and Nakagami-$m$ small-scale fading.

The path loss (in dB) follows the classical log-distance model~\cite{Hasirci2024}:
\begin{equation*}
	PL(d) = \begin{cases}
		20\log_{10}\!\left(\frac{4\pi d}{\lambda}\right), & \text{if } d \leq d_0, \\[10pt]
		PL(d_0) + 10 \cdot \alpha \log_{10}\!\left(\frac{d}{d_0}\right), & \text{if } d > d_0,
	\end{cases}
\end{equation*}
where $d_0$ is the path-loss reference distance (in meters), $\alpha$ is the path-loss exponent, and $\lambda$ is the carrier wavelength (the ratio of the speed of light to the carrier frequency). For the one-dimensional road scenario considered in this paper, we set $d_0 = 1\ \text{m}$ and $\alpha = 2.5$ to reflect the combined effects of waveguiding and ground reflections.

Shadowing is modeled by a random variable $X_\sigma$, which is assumed to follow a Gaussian distribution with mean $0$ and variance $\sigma^2$~\cite{Abbas2015}:
\begin{equation*}
	X_\sigma \sim \mathcal{N}(0,\sigma^2).
\end{equation*}
In the simulations, we set $\sigma = 4$~dB to capture typical shadowing fluctuations in road environments.

Small-scale fading is modeled using the Nakagami-$m$ distribution. The amplitude of the complex baseband channel coefficient $\tilde{h}$ between a transmitter and a receiver follows a Nakagami-$m$ distribution. The corresponding power gain $|\tilde{h}|^2$ follows a gamma distribution:
\begin{equation*}
	|\tilde{h}|^2 \sim \mathrm{Gamma}\!\left(m,\frac{1}{m}\right),
\end{equation*}
where $m \geq 0.5$ is the shape parameter and $\frac{1}{m}$ is the scale parameter of the gamma distribution. The probability density function of the amplitude $|\tilde{h}|$ is given by
\begin{equation*}
	f_{|\tilde{h}|}(x)
	= \frac{2 m^m x^{2m-1}}{\Gamma(m)} \cdot \exp(-m x^2), \quad x \geq 0.
\end{equation*}
When $m = 1$, this model reduces to Rayleigh fading; for $m > 1$ (e.g., $m=2$ in our simulations), it effectively characterizes channels with quasi-line-of-sight propagation conditions.

Under the above channel model, the instantaneous received power at distance $d$ in the linear domain can be written as
\begin{equation*}
	P_r(d) = P_t \cdot 10^{-\frac{PL(d) + X_\sigma}{10}} \cdot |\tilde{h}|^2,
\end{equation*}
where $P_t$ denotes the transmit power. Two nodes are connected when the received power is at least the receiver sensitivity threshold $P_{th}$, i.e.,
\begin{equation*}
	\mathrm{Link}(i, j) =
	\begin{cases}
		1, & \text{if } P_r(d_{ij}) \geq P_{th}, \\
		0, & \text{otherwise}.
	\end{cases}
\end{equation*}
Let $r_{\mathrm{ref}}$ denote the reference Euclidean distance used to calibrate
$P_{th}$. This distance also serves as the connection radius in the
ideal geometric model.
For a physical road of length $L$, we set $r_{\mathrm{ref}}=Lr_n$ in the
minimum-degree experiments and $r_{\mathrm{ref}}=LR_{n,c}$ in the connectivity
experiments, using the appropriate case of
\eqref{eq:connectivity-radius} for each road geometry.
Here $r_{\mathrm{ref}}$ is measured in meters, whereas $r_n$ and $R_{n,c}$
are defined for the unit-length curve.

Assuming that shadowing and small-scale fading are independent,
we have $\mathbb{E}[|\tilde h|^2]=1$ and
$$\mathbb{E}[10^{-\frac{X_\sigma}{10}}]
=\exp\left[\frac{1}{2}\left(\frac{\sigma\ln 10}{10}\right)^2\right].$$
We therefore choose
\begin{equation*}
 P_{th}
 =P_t\,10^{-\frac{PL(r_{\mathrm{ref}})}{10}}
 \exp\!\left[\frac{1}{2}\left(\frac{\sigma\ln 10}{10}\right)^2\right].
\end{equation*}
This choice ensures that $\mathbb{E}[P_r(r_{\mathrm{ref}})]=P_{th}$,
providing a mean-power calibration at the reference distance $r_{\mathrm{ref}}$.
Under the realistic channel model, links remain probabilistic
and may occur beyond $r_{\mathrm{ref}}$ or fail within it.

\subsection{Simulation results}
\raggedbottom

We use $n=5000$ nodes and a total road length of $L=1000$~m.
Nodes are sampled independently and uniformly with respect to arc
length, and each plotted probability is estimated from 5000 independent
Monte Carlo trials. The unit-length radii are multiplied by $L$ to
obtain physical distances. The plots compare three types of results:
\begin{enumerate}
 \item \textbf{Theoretical benchmark:} the asymptotic probability
 $\exp(-e^{-c})$, evaluated using the minimum-degree or
 topology-dependent connectivity radius.
 \item \textbf{Ideal geometric model (IGM):} two nodes are adjacent
 if their Euclidean distance is at most $r_{\mathrm{ref}}$.
 \item \textbf{Realistic channel model (RCM):} adjacency is determined
 by the received-power threshold under the channel model above.
\end{enumerate}
Minimum degree and vertex connectivity are tested separately, through
the events $\delta\geq k+1$ and $\kappa\geq k+1$, respectively.
The theoretical curve is an asymptotic benchmark for IGM; its use
alongside RCM provides a reference for assessing channel effects.

\begin{figure}[!t]
\centering
\begin{minipage}[t]{0.485\textwidth}
\centering
	\includegraphics[width=0.9\linewidth]{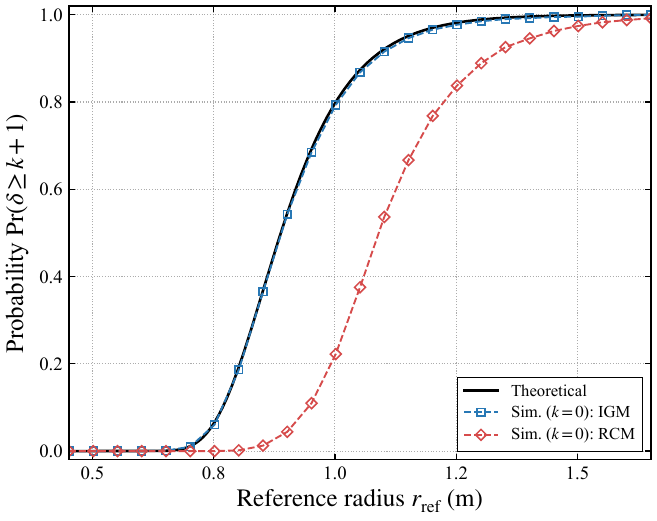}
	\caption{Probability of minimum degree at least one versus reference radius $r_{\mathrm{ref}}$ on a line segment under IGM and RCM ($n=5000$).}
	\label{fig:n5000k0r1}
\end{minipage}
\hfill
\begin{minipage}[t]{0.485\textwidth}
\centering
	\includegraphics[width=0.9\linewidth]{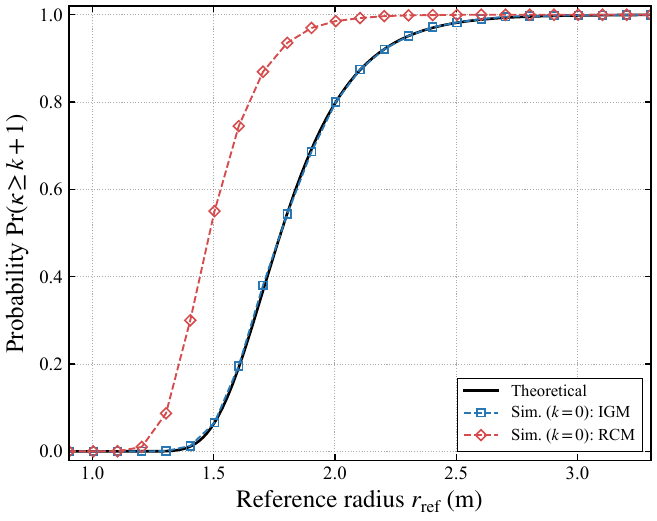}
	\caption{Probability of connectivity versus reference radius $r_{\mathrm{ref}}$ on a line segment under IGM and RCM ($n=5000$).}
	\label{fig:n5000k0r2}
\end{minipage}
\end{figure}

Figs.~\ref{fig:n5000k0r1} and~\ref{fig:n5000k0r2} show the
probabilities of minimum degree at least one and of connectivity,
respectively, on a line segment. For $k=0$, the horizontal axes show the physical reference
radius $r_{\mathrm{ref}}$, parameterized by $Lr_n$ for the
minimum-degree plot and by $LR_{n,c}=2Lr_n$ for the
connectivity plot.
Under IGM, both simulated probabilities closely follow their theoretical
curves through the transition from unlikely to likely occurrence. The
connectivity transition occurs at a larger radius than the disappearance
of isolated vertices. This distinction is consistent with the two
threshold scales: a graph may have no isolated vertices while still
consisting of several disconnected components, separated by gaps that
require longer edges to bridge.

Under RCM, the minimum-degree transition shifts to larger radii, whereas
the connectivity transition shifts to smaller radii relative to IGM.
These opposite shifts concern different graph properties and do not
conflict with the fact that connectivity requires the absence of isolated
vertices. Shadowing and fading can remove links between nearby nodes,
increasing the chance that a vertex has insufficient degree. At the same
time, favorable channel realizations can create links beyond the
reference radius and bridge gaps between otherwise disconnected groups.
The plots suggest that the first effect dominates the minimum-degree
comparison, while the second is more influential for connectivity under
the chosen channel parameters. Under the channel model and parameter settings considered,
the simulations indicate that shadowing and fading affect
local neighbor availability and global connectivity differently.

\begin{figure}[!t]
\centering
\begin{minipage}[t]{0.485\textwidth}
\centering
	\includegraphics[width=0.9\linewidth]{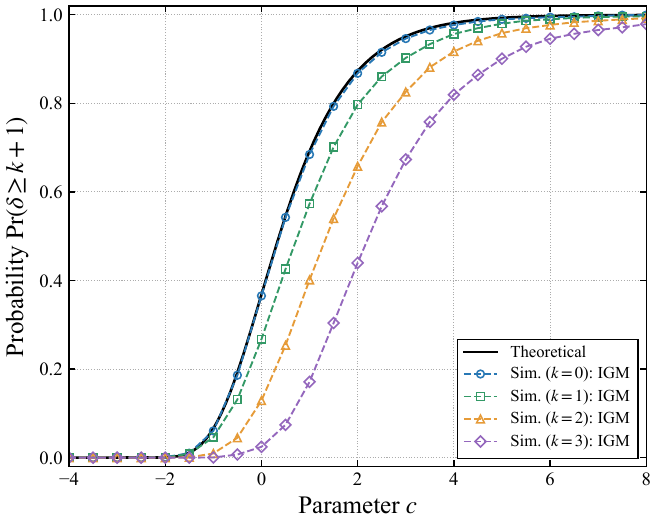}
	\caption{Probability of minimum degree at least $k+1$ versus parameter $c$ on a line segment under IGM ($n=5000$, $k=0,1,2$).}
	\label{fig:n5000_ideal}
\end{minipage}
\hfill
\begin{minipage}[t]{0.485\textwidth}
\centering
	\includegraphics[width=0.9\linewidth]{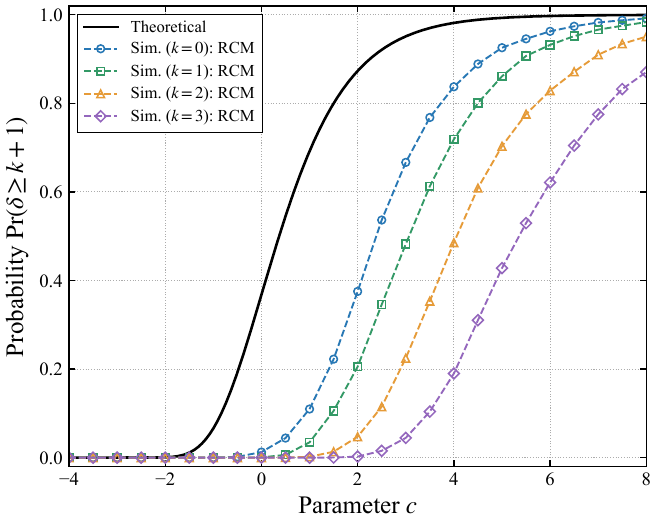}
	\caption{Probability of minimum degree at least $k+1$ versus parameter $c$ on a line segment under RCM ($n=5000$, $k=0,1,2$).}
	\label{fig:n5000_fading}
\end{minipage}
\end{figure}

The dependence of the minimum-degree probability on $k$ is examined
on a line segment for $k=0,1,2$, using $c$ as the horizontal
coordinate (Figs.~\ref{fig:n5000_ideal} and~\ref{fig:n5000_fading}).
Under IGM, the $k=0$ curve is close to $\exp(-e^{-c})$, while the
curves for larger $k$ show increasingly visible rightward deviations
at $n=5000$. Thus, in the transition region, the asymptotic benchmark
can overestimate the finite-sample probability of meeting the degree
requirement. Since $r_n$ already includes the $k$-dependent normalization,
{the observed displacement reflects finite-sample effects after normalization. Convergence for each fixed $k$ allows the approximation errors for $k=0,1,2$ to differ at the same sample size.}

The RCM curves move further toward larger values of $c$, consistent with
the radius-based comparison in Fig.~\ref{fig:n5000k0r1}. For a fixed $k$,
increasing $c$ increases the reference radius, so this displacement means
that a larger radius is needed to achieve the same minimum-degree
probability. The event requires every vertex to have at least $k+1$
neighbors and is therefore sensitive to vertices with unusually few
successful links. A favorable channel realization elsewhere cannot
compensate for a vertex that still falls below this requirement. This
local constraint helps explain why occasional long links need not offset
the loss of nearby links in the minimum-degree experiments.

\begin{figure}[!t]
\centering
\begin{minipage}[t]{0.485\textwidth}
\centering
	\includegraphics[width=0.9\linewidth]{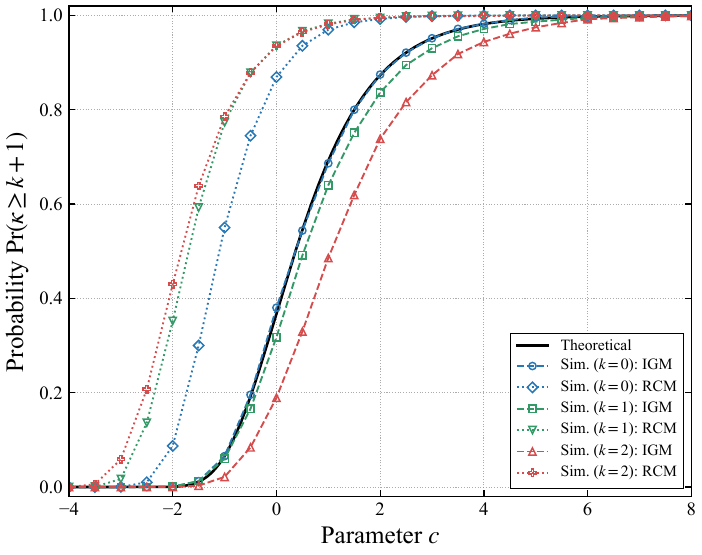}
	\caption{Probability of achieving $(k+1)$-vertex connectivity versus parameter $c$ on a line segment under IGM and RCM ($n=5000$, $k=0,1,2$).}
	\label{fig:n5000_k_straight}
\end{minipage}
\hfill
\begin{minipage}[t]{0.485\textwidth}
\centering
	\includegraphics[width=0.9\linewidth]{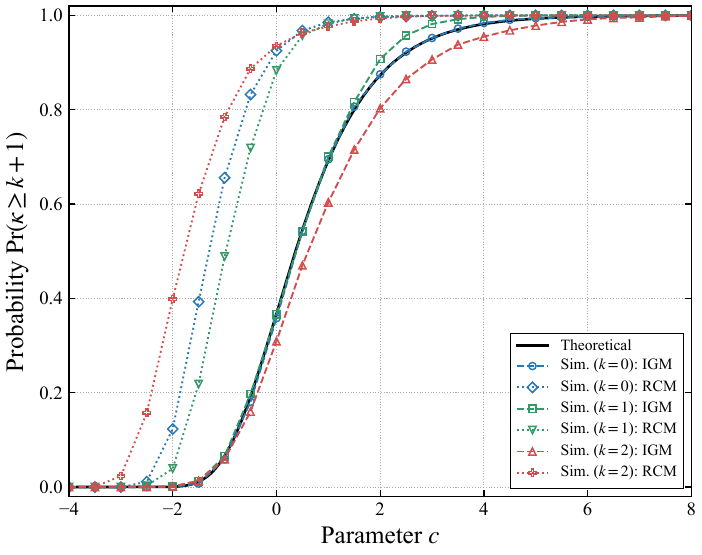}
	\caption{Probability of achieving $(k+1)$-vertex connectivity versus parameter $c$ on a circle under IGM and RCM ($n=5000$, $k=0,1,2$).}
	\label{fig:n5000_k_circle}
\end{minipage}
\end{figure}

Figs.~\ref{fig:n5000_k_straight} and~\ref{fig:n5000_k_circle}
present the probabilities of achieving $1$-, $2$-, and
$3$-vertex connectivity on a line segment and a circle,
respectively, corresponding to $k=0,1,2$. Both figures use
$c$ as the horizontal axis, with the physical reference
radius given by $r_{\mathrm{ref}}=LR_{n,c}$. For the line
segment, $R_{n,c}=2r_n$, whereas the circle uses the
closed-curve normalization in \eqref{eq:connectivity-radius}.
Consequently, equal values of $c$ generally correspond to
different physical reference radii in the two figures.
The distinct normalizations reflect the spacing conditions
for connectivity: after vertex deletions, one sufficiently
long gap disconnects an interval graph, while at least two
such gaps are needed on a circle. Both normalizations yield
the common asymptotic IGM benchmark $\exp(-e^{-c})$,
allowing the theoretical predictions to be examined using
the radius formula appropriate to each geometry.

Under IGM, the simulated connectivity probabilities exhibit
finite-sample deviations from the common benchmark, and
these deviations vary with $k$ and the geometry. In
particular, the circular $k=1$ curve lies above the benchmark
over part of the transition, indicating that the limiting
expression underestimates the connectivity probability
there at $n=5000$. Such deviations are consistent with the
asymptotic nature of the result, which describes convergence
as $n$ increases without prescribing the direction of the
finite-sample error. Under RCM, the curves shift toward
smaller values of $c$ relative to their IGM counterparts.
Since $R_{n,c}$ increases with $c$ for each fixed geometry
and $k$, this shift indicates that a given connectivity
probability is attained at a smaller reference radius under
the channel conditions considered. This behavior is
consistent with favorable channel realizations creating
longer links that bridge otherwise separated groups of
vertices.

\begin{figure}[!t]
\centering
\begin{subfigure}[t]{0.19\textwidth}
\centering
\includegraphics[width=\linewidth]{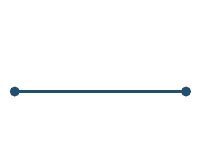}
\caption{Straight line.}
\label{fig:geometry_straight}
\end{subfigure}
\hfill
\begin{subfigure}[t]{0.19\textwidth}
\centering
\includegraphics[width=\linewidth]{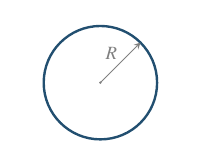}
\caption{Circle.}
\label{fig:geometry_circle}
\end{subfigure}
\hfill
\begin{subfigure}[t]{0.19\textwidth}
\centering
\includegraphics[width=\linewidth]{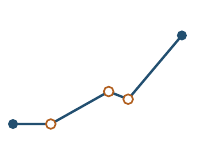}
\caption{Four-segment polyline.}
\label{fig:geometry_polyline}
\end{subfigure}
\hfill
\begin{subfigure}[t]{0.19\textwidth}
\centering
\includegraphics[width=\linewidth]{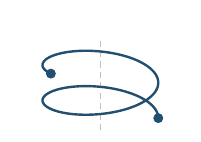}
\caption{Helix.}
\label{fig:geometry_helix}
\end{subfigure}
\hfill
\begin{subfigure}[t]{0.19\textwidth}
\centering
\includegraphics[width=\linewidth]{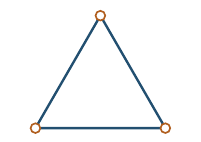}
\caption{Triangle.}
\label{fig:geometry_triangle}
\end{subfigure}
\caption{Five road geometries of total arc length $L=1000$~m:
(a)~straight line; (b)~circle; (c)~four-segment polyline;
(d)~helix; (e)~equilateral triangle.
Filled dots indicate endpoints, and hollow circles indicate
non-smooth points. Schematics are not to scale.}
\label{fig:geometry_models}
\end{figure}

\begin{figure}[!t]
 \centering
 \includegraphics[width=0.95\textwidth]{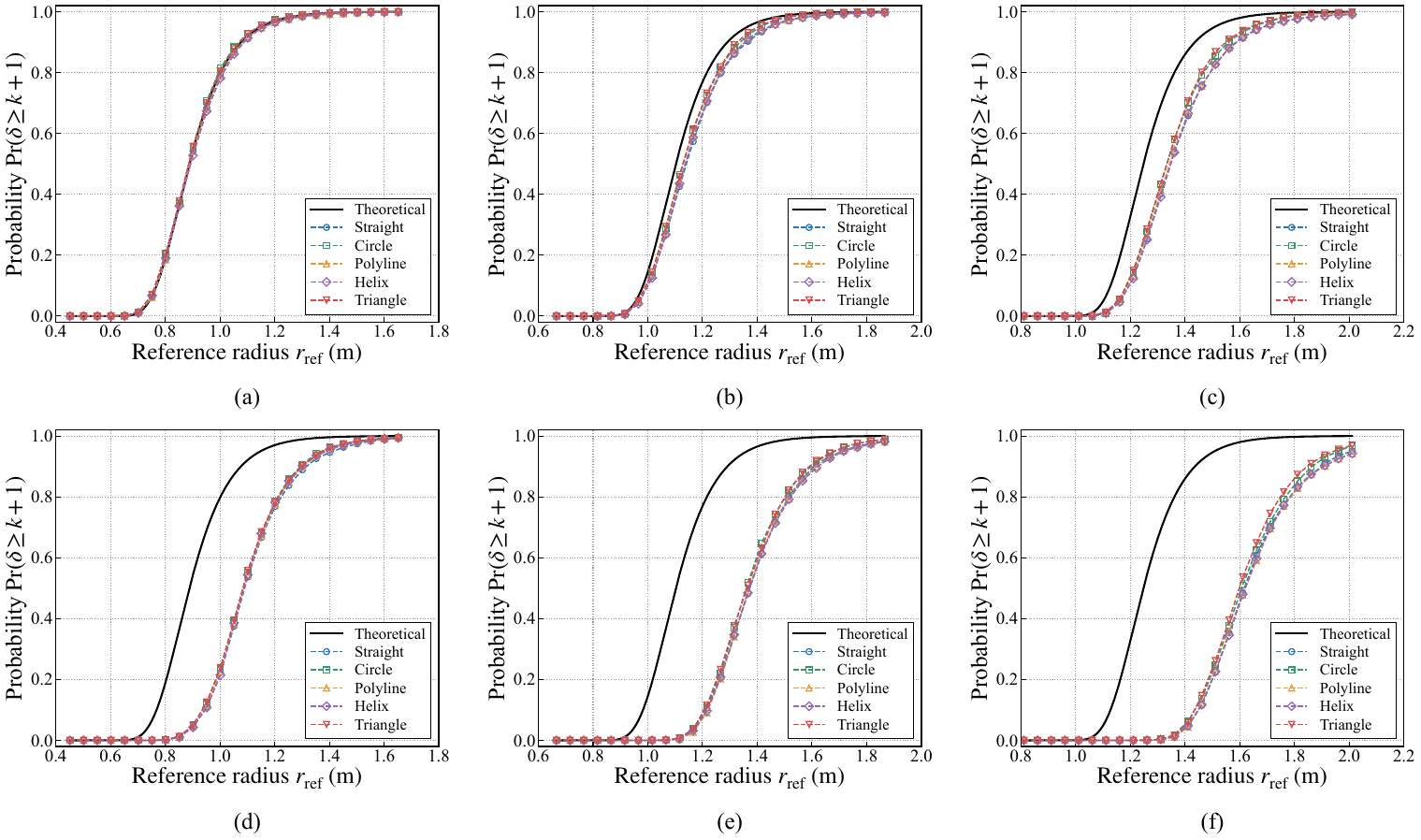}
 \caption{Probability of minimum degree at least $k+1$ versus physical reference radius for five road geometries ($n=5000$).
 Panels (a)--(c) show IGM results for $k=0,1,2$, respectively; panels (d)--(f) show RCM results for the same values of $k$.}
 \label{fig:min-degree-shapes}
\end{figure}

\begin{figure}[!t]
 \centering
 \includegraphics[width=0.95\textwidth]{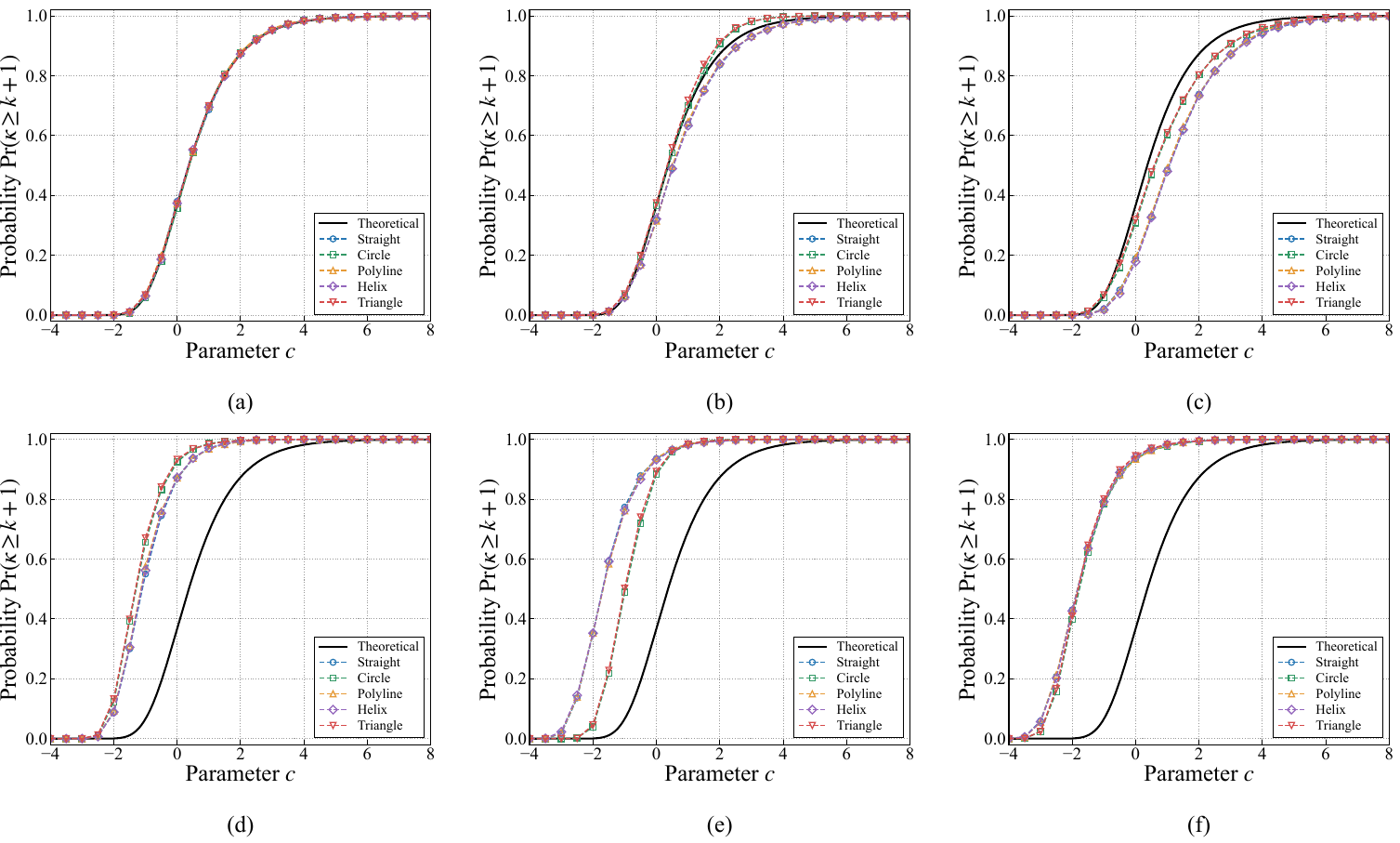}
 \caption{Probability of achieving $(k+1)$-vertex connectivity versus parameter $c$ for five road geometries ($n=5000$).
 Panels (a)--(c) show IGM results for $k=0,1,2$, respectively; panels (d)--(f) show RCM results for the same values of $k$.}
 \label{fig:connectivity-shapes}
\end{figure}

To examine how road geometry affects minimum degree and
vertex connectivity, we consider the five road shapes shown
in Fig.~\ref{fig:geometry_models}, including closed and
non-closed curves, smooth curves and curves with corners,
and planar and nonplanar configurations. The comparison
examines the finite-sample behavior of the theoretical
predictions across these geometries, with the total arc
length and number of nodes fixed at $L=1000$~m and $n=5000$,
respectively. The line segment lies along the $x$-axis,
and the circle lies in the $x$--$y$ plane with radius
$\frac{L}{2\pi}$. The three-dimensional polyline starts at the
origin and consists of four successive segments of lengths
$200$, $300$, $100$, and $400$~m, with respective unit
direction vectors $\mathbf u_1=(1,0,0)$,
$\mathbf u_2=(0.8,0.6,0)$,
$\mathbf u_3=\frac{(9,-4,1)}{\sqrt{98}}$, and
$\mathbf u_4=\frac{(5,0,1)}{\sqrt{26}}$.
The helix winds around the $z$-axis with radius $100$~m
and pitch $50$~m per turn and is truncated to arc length $L$.
The equilateral triangle lies in the $x$--$y$ plane with
side length $\frac{L}{3}$. The line segment, polyline, and helix
are non-closed, whereas the circle and triangle are closed.

Figs.~\ref{fig:min-degree-shapes}
and~\ref{fig:connectivity-shapes} present the corresponding
minimum-degree and vertex-connectivity probabilities,
respectively. In both figures, the columns correspond
to $k=0,1,2$, and the top and bottom rows show the IGM
and RCM results, respectively. The minimum-degree results
are plotted against the physical reference radius
$r_{\mathrm{ref}}$, whereas the vertex-connectivity results
are plotted against $c$, with
$r_{\mathrm{ref}}=LR_{n,c}$.
For vertex connectivity, the radius normalization differs
between closed and non-closed curves, so equal values of
$c$ generally correspond to different physical reference
radii. Each geometry is compared with the common asymptotic
benchmark using its corresponding radius normalization.

For each fixed $k$, the IGM minimum-degree curves nearly
overlap across all five geometries, as shown in
Fig.~\ref{fig:min-degree-shapes}(a)--(c).
The curves closely follow the theoretical benchmark
for $k=0$, while a shift toward larger radii becomes
more apparent for $k=1,2$. Under RCM, the curves in
panels (d)--(f) shift further to the right relative
to their IGM counterparts, indicating that a larger
reference radius is required to attain a given
minimum-degree probability under the channel conditions
considered. Within each channel model, the small
differences among the five geometries indicate that
the minimum-degree probabilities are relatively
insensitive to the particular road shape in these
experiments. This similarity extends to both the
geometries with corners and the smooth spatial helix.

Fig.~\ref{fig:connectivity-shapes}(a)--(c) shows the IGM
vertex-connectivity probabilities. For $k=0$, the curves
are close to the common asymptotic benchmark.
For $k=1$, the circle and triangle curves lie slightly
above the benchmark over part of the transition,
whereas the curves for the non-closed geometries lie
below it. For $k=2$, the transitions shift toward
larger values of $c$, with a more pronounced shift
for the non-closed geometries. These results illustrate
how finite-sample deviations vary with $k$ and with
whether the supporting curve is closed. The curves
remain close within each group of closed or non-closed
geometries, suggesting that the detailed road shape
has a comparatively small effect on the
vertex-connectivity probabilities in these examples.

Under RCM, the connectivity curves in
Fig.~\ref{fig:connectivity-shapes}(d)--(f) shift toward
smaller values of $c$ relative to their IGM counterparts.
Since $R_{n,c}$ increases with $c$ for each fixed geometry
and $k$, a given vertex-connectivity probability is
therefore attained at a smaller reference radius.
This trend contrasts with the minimum-degree results
in Fig.~\ref{fig:min-degree-shapes}.
These contrasting trends may be explained by the effects
of channel fluctuations on links at different distances.
Channel fluctuations can weaken some nearby links while
also creating longer links that bridge otherwise
separated groups of vertices. The loss of nearby links
can make the minimum-degree condition harder to satisfy,
whereas the additional longer links can improve global
connectivity. The simulations exhibit these contrasting
effects across the five road geometries under the channel
model and parameter settings considered.

\section{Conclusion}
This paper has characterized the critical transmission radii of random geometric graphs on
one-dimensional spatial curves. Under the hard geometric model, the minimum-degree and
connectivity thresholds have leading terms $\frac{\log n}{2n}$ and
$\frac{\log n}{n}$, respectively. The lower-order connectivity normalization
depends on whether the curve is closed. On a circle, the natural limiting
law also depends on whether the target connectivity $k+1$ is even or odd; the
calibration in \eqref{eq:connectivity-radius} expresses both cases
using the common probability limit $\exp(-e^{-c})$. Additional simulations under a
realistic channel model suggest that channel randomness may have opposite
effects on local and global connectivity: it may increase the radius required
to attain a given minimum-degree probability while reducing the radius
needed to attain a given connectivity probability. These RCM results should be interpreted as numerical observations
beyond the hard geometric model. Future work will extend the analysis to random
geometric graphs on two-dimensional surfaces, non-uniform node distributions,
and soft random connection models with realistic wireless channels.

\bibliographystyle{IEEEtran}
\bibliography{IEEETON2026BAug}

\appendices
\section{Proof of Lemma~\ref{lem:spacing-counts}}
\label{app:spacing-counts}
\begin{spacingcountsrestated}
	Fix an integer $q\geq1$ and $d\in\mathbb{R}$, and set
	$r=a_{n,q}(d)$. As $n\to\infty$,
	{\begin{equation}\label{eq:spacing-poisson_APP}
		Z_n^{(q)}(r)\xrightarrow{\mathcal D}\operatorname{Poisson}(e^{-d}),
		\quad
		\mathbb{E}[Z_n^{(q)}(r)]\to e^{-d},
	\end{equation}}
	where $\xrightarrow{\mathcal D}$ denotes convergence in distribution
	and $\operatorname{Poisson}(\lambda)$ denotes the Poisson distribution
	with mean $\lambda$.
	With probability tending to one, no two $q$-order spacings longer
	than $r$ share an elementary spacing. If $q\geq2$, then
	\[
		\Pr\{M_n^{(q-1)}>r\}\to 0.
	\]
	Moreover, in every fixed circular arc of positive length, the
	number of $(q+1)$-order spacings lying wholly in that arc and
	exceeding $r$ tends to infinity in probability.
	These conclusions remain valid with $r=a_{n,q}(d_n)$ for every
	deterministic sequence $d_n\to d$.
\end{spacingcountsrestated}

{Fix $q$ and $d$, take $r=a_{n,q}(d)$ as in~\eqref{eq:spacing-radius-normalization}, and write
\begin{equation}\label{eq:app-threshold}
t_n:=nr=\log n+(q-1)\log\log n+d-\log((q-1)!).
\end{equation}
We first record two gamma tail estimates.}

\begin{lemma}\label{lem:app-window-tail}
For each positive integer $h$, let
{
\begin{equation}\label{eq:gamma-tail}
Q_h(t)
:=
\Pr\{\operatorname{Gamma}(h,1)>t\}
=
e^{-t}\sum_{j=0}^{h-1}\frac{t^j}{j!},
\quad t\geq0,
\end{equation}
}
where the gamma distribution has shape $h$ and unit scale. In particular,
\begin{equation*}
nQ_q(t_n)\to e^{-d}.
\end{equation*}
Fix integers $q\geq2$ and $1\leq a\leq q-1$. Let $\zeta_0,\zeta_1,\zeta_2$ be independent gamma variables with respective shapes $q-a,a,a$ and unit scale. There exists a finite constant $C_{q,a}$ depending only on $q$ and $a$ such that, for all $t\geq1$,
\begin{equation}\label{eq:overlapping-exceedances}
\Pr\{\zeta_0+\zeta_1>t,\ \zeta_0+\zeta_2>t\}
\leq C_{q,a}e^{-t}t^{q-a-1}.
\end{equation}
\end{lemma}
\begin{proof}
Repeated integration by parts of the gamma density over $[t,\infty)$ gives~\eqref{eq:gamma-tail}. By~\eqref{eq:app-threshold},
\[
\frac{t_n}{\log n}\to1,\quad
ne^{-t_n}=\frac{(q-1)!\,e^{-d}}{(\log n)^{q-1}}.
\]
Since $q$ is fixed and $t_n\to\infty$, the leading term dominates the finite sum in~\eqref{eq:gamma-tail} for $h=q$. Hence
\[
{nQ_q(t_n) \sim\frac{ne^{-t_n}t_n^{q-1}}{(q-1)!} =e^{-d}\left(\frac{t_n}{\log n}\right)^{q-1}\to e^{-d}.}
\]

Conditioning on $\zeta_0$ gives, for $t\geq1$,
\begin{equation}
	\begin{aligned}
		&\Pr\{\zeta_0+\zeta_1>t,\ \zeta_0+\zeta_2>t\}\\
		=&\int_0^\infty
		\Pr\{\zeta_1>t-s,\ \zeta_2>t-s\}
		\frac{s^{q-a-1}e^{-s}}{(q-a-1)!}\,\mathrm ds\\
		=&\int_t^\infty
		\frac{s^{q-a-1}e^{-s}}{(q-a-1)!}\,\mathrm ds +\int_0^t
		\frac{s^{q-a-1}e^{-s}}{(q-a-1)!}
		Q_a(t-s)^2\,\mathrm ds\\
		=&Q_{q-a}(t)+\frac{e^{-t}}{(q-a-1)!} \int_0^t(t-u)^{q-a-1}e^{-u}
		\left(\sum_{j=0}^{a-1}\frac{u^j}{j!}\right)^2\mathrm du\\
		\leq&Q_{q-a}(t)+\frac{e^{-t}t^{q-a-1}}{(q-a-1)!} \int_0^\infty e^{-u}
		\left(\sum_{j=0}^{a-1}\frac{u^j}{j!}\right)^2\,\mathrm du\\
		\leq&C_{q,a}e^{-t}t^{q-a-1}.
	\end{aligned}
\end{equation}
The conditional probability is one for $s\geq t$ and equals $Q_a(t-s)^2$ for $s<t$. The substitution $u=t-s$ gives the third equality. For the first inequality, bound $(t-u)^{q-a-1}$ by $t^{q-a-1}$ and extend the integral to $[0,\infty)$. The resulting integral is finite. Moreover, for $t\geq1$,
\[
Q_{q-a}(t)
=e^{-t}\sum_{j=0}^{q-a-1}\frac{t^j}{j!}
\leq e^{-t}t^{q-a-1}
\sum_{j=0}^{q-a-1}\frac{1}{j!}.
\]
Combining the two bounds proves~\eqref{eq:overlapping-exceedances}.
\end{proof}

{Following the proof of Theorem~1 in Holst~\cite{holst1980multiple}, we express the circular spacings in terms of independent exponentials. A spacing of order $q$ is then represented by a sum of $q$ consecutive exponential variables divided by their common normalizing factor. Two spacings that share an elementary spacing have a common summand in their numerators. Choose a sample point by its original label, independently of the observed locations, and use it as the starting point to relabel the elementary spacings cyclically as $\Delta_1,\ldots,\Delta_n$. This cyclic shift preserves the maximum spacing and the exceedance count at each order. Under this labeling,}

\[
(\Delta_1,\ldots,\Delta_n)
\stackrel{\mathcal{D}}{=}
\left(\frac{X_1}{T_n},\ldots,\frac{X_n}{T_n}\right),
\quad T_n=\sum_{i=1}^nX_i,
\]
where the $X_i$ are independent unit-mean exponential variables and $\stackrel{\mathcal D}{=}$ denotes equality in distribution. Write
\begin{equation}\label{eq:app-window-sum}
Y_i^{(h)}=\sum_{j=0}^{h-1}X_{i+j},
\end{equation}
with indices taken cyclically. We call the consecutive variables $X_i,\ldots,X_{i+h-1}$ a window and $Y_i^{(h)}$ its sum. Two windows overlap if they share an exponential variable.

{The $q$-order spacing starting at $i$ is represented by $\frac{Y_i^{(q)}}{T_n}$. In particular,
\begin{equation}\label{eq:app-window-count}
Z_n^{(q)}(r)\stackrel{\mathcal D}{=}
\sum_{i=1}^n\mathbf1\{Y_i^{(q)}>rT_n\}.
\end{equation}}

Since $T_n\sim\operatorname{Gamma}(n,1)$ has mean and variance $n$, Chebyshev's inequality~\cite{blitzstein2019introduction} gives $\frac{T_n}{n}=1+O_p(n^{-\frac{1}{2}})$. Together with~\eqref{eq:app-threshold}, this gives
\begin{equation}\label{eq:spacing-random-normalization}
	rT_n=t_n+o_p(1).
\end{equation}

{For spacings in a fixed arc, choose a deterministic parameter origin and order the sample parameters as $\tau_1<\cdots<\tau_n$. Cutting the circle at that origin and adjoining $\tau_0=0$ and $\tau_{n+1}=1$ gives $n+1$ interval spacings $D_i=\tau_{i+1}-\tau_i$. By the uniform spacing representation~\cite{david2004order},
\begin{equation}\label{eq:app-interval-spacing-representation}
(D_0,\ldots,D_n)\stackrel{\mathcal D}{=}
\left(\frac{V_0}{T_{n+1}},\ldots,\frac{V_n}{T_{n+1}}\right),
\end{equation}
where the $V_j$ are independent unit-mean exponentials and $T_{n+1}=\sum_{j=0}^n V_j$. Its mean and variance are both $n+1$, so Chebyshev's inequality gives $\frac{T_{n+1}}{n}=1+O_p(n^{-\frac{1}{2}})$. By~\eqref{eq:app-threshold},
\begin{equation}\label{eq:app-interval-normalization}
rT_{n+1}-t_n
=t_n\!\left(\frac{T_{n+1}}{n}-1\right)=O_p\!\left(\frac{\log n}{\sqrt n}\right)=o_p(1).
\end{equation}}

With the exponential representation and tail estimates in hand, we first fix $d$ and prove the lemma in three assertions. We then show that the conclusions remain valid when $d$ is replaced by a deterministic sequence $d_n\to d$.

\begin{assertion}\label{app:assert-count}
{Let $r=a_{n,q}(d)$ and recall that $Z_n^{(q)}(r)$ counts} the $q$-order circular spacings longer than $r$. As $n\to\infty$,
\begin{equation}\label{eq:app-count-limits}
Z_n^{(q)}(r)\xrightarrow{\mathcal D}\operatorname{Poisson}(e^{-d}),
\quad
\mathbb E[Z_n^{(q)}(r)]\to e^{-d}.
\end{equation}
\end{assertion}

{
\begin{proof}
At the deterministic threshold $t_n$, write
\[
W_n=\sum_{i=1}^n\mathbf1\{Y_i^{(q)}>t_n\}.
\]
Replacing $t_n$ by $rT_n$ gives a count with the same distribution as $Z_n^{(q)}(r)$ by~\eqref{eq:app-window-count}. We first obtain the limit law of $W_n$. For a fixed positive integer $b$, write $(x)_b=x(x-1)\cdots(x-b+1)$. By the factorial moment method described by Barbour~\cite{barbour1982poisson}, convergence of $\mathbb E[(W_n)_b]$ to $(e^{-d})^b$ for every such $b$ implies $W_n\xrightarrow{\mathcal D}\mathrm{Poisson}(e^{-d})$.

Each ordered tuple of $b$ distinct windows is specified by its starting indices. These tuples form the set
\[
\mathrm{Set}_b=\{(i_1,\ldots,i_b)\in\{1,\ldots,n\}^b:
 i_j\ne i_k\ (j<k)\},
\]
whose size is
\begin{equation}\label{eq:app-tuples-total}
\#\mathrm{Set}_b=(n)_b=n^b+O(n^{b-1}).
\end{equation}
The quantity $(W_n)_b$ counts the ordered selections of $b$ distinct windows whose sums all exceed $t_n$. Summing the indicator of this event over the possible index tuples gives
\[
(W_n)_b=\sum_{(i_1,\ldots,i_b)\in\mathrm{Set}_b}
\mathbf1\!\left\{\bigcap_{\ell=1}^b\{Y_{i_\ell}^{(q)}>t_n\}\right\}.
\]
Taking expectations yields
\begin{equation}\label{eq:app-factorial-sum}
\mathbb E[(W_n)_b]=\sum_{(i_1,\ldots,i_b)\in\mathrm{Set}_b}
\Pr\!\left\{\bigcap_{\ell=1}^b\{Y_{i_\ell}^{(q)}>t_n\}\right\}.
\end{equation}
Split this sum according to whether two window sums in the tuple share an exponential summand. A tuple with an overlapping pair has $b\geq2$. There are $\binom b2$ choices for the positions of the pair and $n$ choices for the first starting index. For $n>2q$, at most $2(q-1)$ cyclic starting indices give a second window overlapping the first. Each remaining index has at most $n$ choices. The number of such tuples is thus bounded by
\begin{equation}\label{eq:app-tuples-overlap}
\binom b2\,n\,2(q-1)n^{b-2}=O(n^{b-1}).
\end{equation}

Group windows that overlap directly or are joined by a chain of overlaps. Exceedance events for different groups are independent because they involve disjoint sets of exponential variables. Suppose there are $m$ groups, of which $v\geq1$ contain at least two windows. For a fixed grouping of the $b$ positions, take the first window in each group as a reference. Any other window in its group can be reached in at most $b-1$ steps, each changing the starting index by at most $q-1$ in either direction modulo $n$. Once the $m$ reference starts are fixed, the number of possible relative positions is bounded in terms of $b$ and $q$. Each grouping therefore accounts for $O(n^m)$ tuples.

A single window sum in~\eqref{eq:app-window-sum} has the $\mathrm{Gamma}(q,1)$ distribution. Since $nQ_q(t_n)\to e^{-d}$ by Lemma~\ref{lem:app-window-tail},
\begin{equation}\label{eq:app-single-window-tail}
\Pr\{Y_i^{(q)}>t_n\}=Q_q(t_n)=\frac{e^{-d}+o(1)}{n}=O(n^{-1}).
\end{equation}
For the remaining groups, recall from~\eqref{eq:app-threshold} that
\[
e^{-t_n}=\frac{(q-1)!\,e^{-d}}{n(\log n)^{q-1}},
\quad \frac{t_n}{\log n}\to1.
\]
Choose an overlapping pair in such a group, with starts $i$ and $i+a$, $1\leq a\leq q-1$. For $n>2q$, the two sums share $q-a$ terms and each has $a$ exclusive terms. These three sets of terms are disjoint, so~\eqref{eq:overlapping-exceedances} gives
\[
\begin{aligned}
&\Pr\{Y_i^{(q)}>t_n,\ Y_{i+a}^{(q)}>t_n\}\\
\leq&\, C_{q,a}e^{-t_n}t_n^{q-a-1}\\
=&\,\frac{C_{q,a}(q-1)!\,e^{-d}}{n(\log n)^a}
       \left(\frac{t_n}{\log n}\right)^{q-a-1}
=O\!\left(\frac{1}{n\log n}\right).
\end{aligned}
\]
The bound holds uniformly over the finitely many offsets $a$ and also bounds the probability that all window sums in the group exceed $t_n$. Multiplying the $m-v$ single-window bounds in~\eqref{eq:app-single-window-tail} and the $v$ remaining bounds, then summing over the tuples for this grouping, gives
\[
O(n^m)[O(n^{-1})]^{m-v}[O((n\log n)^{-1})]^v
=O((\log n)^{-v}).
\]
Since $b$ is fixed, there are $O(1)$ groupings, each with $v\geq1$. The total contribution of the overlapping tuples is therefore
\begin{equation}\label{eq:app-overlap-contribution}
O(1)\,O\!\left(\frac{1}{\log n}\right)=O\!\left(\frac{1}{\log n}\right)\to0.
\end{equation}
By~\eqref{eq:app-tuples-total} and~\eqref{eq:app-tuples-overlap}, $n^b+O(n^{b-1})$ tuples have pairwise disjoint windows (exactly $n$ when $b=1$). For each tuple, independence gives joint exceedance probability $Q_q(t_n)^b$. By Lemma~\ref{lem:app-window-tail}, their contribution is
\begin{equation}\label{eq:app-disjoint-contribution}
\bigl(n^b+O(n^{b-1})\bigr)Q_q(t_n)^b\to(e^{-d})^b.
\end{equation}
Adding~\eqref{eq:app-overlap-contribution} and~\eqref{eq:app-disjoint-contribution} in~\eqref{eq:app-factorial-sum} gives
\[
\mathbb E[(W_n)_b]
=O\!\left(\frac{1}{\log n}\right)+\bigl(n^b+O(n^{b-1})\bigr)Q_q(t_n)^b
\to(e^{-d})^b.
\]
This holds for every fixed $b$, hence
\[
\sum_{i=1}^n\mathbf1\{Y_i^{(q)}>t_n\}
\xrightarrow{\mathcal D}\mathrm{Poisson}(e^{-d}).
\]

For each fixed $\varepsilon>0$,~\eqref{eq:spacing-random-normalization} gives $t_n-\varepsilon\leq rT_n\leq t_n+\varepsilon$ with probability tending to one. On this event, monotonicity of the count for the same window sums gives
\[
\begin{aligned}
\sum_{i=1}^n\mathbf1\{Y_i^{(q)}>t_n+\varepsilon\}
\leq\sum_{i=1}^n\mathbf1\{Y_i^{(q)}>rT_n\}
\leq\sum_{i=1}^n\mathbf1\{Y_i^{(q)}>t_n-\varepsilon\}.
\end{aligned}
\]
The middle count has the law of $Z_n^{(q)}(r)$ by~\eqref{eq:app-window-count}. Since $t_n\pm\varepsilon=na_{n,q}(d\pm\varepsilon)$, the bounding counts converge in distribution to Poisson variables with respective means $e^{-d-\varepsilon}$ and $e^{-d+\varepsilon}$. At each continuity point of the limiting distribution function, the two Poisson distribution functions converge to the same value as $\varepsilon\to0$. Taking $n\to\infty$ first and then letting $\varepsilon\to0$ gives the distributional limit in~\eqref{eq:app-count-limits}.

For the expectation, condition on the location of a sample point with a fixed label. The number of other points in the forward arc of length $r$ has distribution $\mathrm{Bin}(n-1,r)$. The forward spacing of order $q$ from that point exceeds $r$ precisely when the arc contains at most $q-1$ other points. By symmetry and linearity of expectation,
\[
\mathbb E[Z_n^{(q)}(r)]
=n\sum_{j=0}^{q-1}\binom{n-1}{j}r^j(1-r)^{n-1-j}.
\]
By~\eqref{eq:app-threshold}, $t_n=nr=O(\log n)$ and $nr^2\to0$. For fixed $j$, $(1-r)^{n-1-j}\sim e^{-t_n}$ and $\binom{n-1}{j}\sim \frac{n^j}{j!}$. Thus, uniformly for $0\leq j<q$,
\[
\binom{n-1}{j}r^j(1-r)^{n-1-j}
=e^{-t_n}\frac{t_n^j}{j!}(1+o(1)).
\]
Summing and applying Lemma~\ref{lem:app-window-tail} gives
\[
\begin{aligned}
\mathbb E[Z_n^{(q)}(r)]
=ne^{-t_n}\left(\sum_{j=0}^{q-1}\frac{t_n^j}{j!}\right)(1+o(1))
=nQ_q(t_n)(1+o(1))\to e^{-d}.
\end{aligned}
\]
\end{proof}
}

{
\begin{assertion}\label{app:assert-overlap}
For $q\geq2$ and $n>2q$, each unordered pair of circular spacings of order $q$ that share an elementary spacing has a unique ordering of its starting indices as $i,i+a$ modulo $n$, where $1\leq a\leq q-1$. As $n\to\infty$,
\begin{equation}\label{eq:app-overlap-limit}
\Pr\!\left\{\bigcup_{i=1}^n\bigcup_{a=1}^{q-1}
\left\{\sum_{j=0}^{q-1}\Delta_{i+j}>r,\
\sum_{j=0}^{q-1}\Delta_{i+a+j}>r\right\}\right\}\to0.
\end{equation}
For $q=1$ the union is empty. For $q\geq2$, we also have $\Pr\{M_n^{(q-1)}>r\}\to0$.
\end{assertion}

\begin{proof}
For $q=1$ the assertion is immediate. Suppose $q\geq2$ and $n>2q$. In cyclic order it takes $a\leq q-1$ steps to reach $i+a$ from $i$, but $n-a>q-1$ steps to return. Thus each overlapping pair occurs once in~\eqref{eq:app-overlap-limit}. By the joint circular spacing representation and~\eqref{eq:app-window-sum}, its left-hand side equals the probability that there exists an overlapping pair whose window sums both exceed $rT_n$. On $rT_n\geq t_n-1$, both sums then exceed $t_n-1$. Separating off the event $rT_n<t_n-1$ and summing over possible pairs gives
\[
\begin{aligned}
&\Pr\!\left\{\bigcup_{i=1}^n\bigcup_{a=1}^{q-1}
\{Y_i^{(q)}>rT_n,\ Y_{i+a}^{(q)}>rT_n\}\right\}\\
\leq&\,\Pr\{rT_n<t_n-1\}+\sum_{i=1}^n\sum_{a=1}^{q-1}
\Pr\{Y_i^{(q)}>t_n-1,\ Y_{i+a}^{(q)}>t_n-1\}.
\end{aligned}
\]
The first term tends to zero by~\eqref{eq:spacing-random-normalization}. Lemma~\ref{lem:app-window-tail} bounds the second term by
\[
n\sum_{a=1}^{q-1}C_{q,a}e^{-(t_n-1)}(t_n-1)^{q-a-1}
=O\!\left(\frac{1}{\log n}\right),
\]
since $ne^{-t_n}=(q-1)!\,e^{-d}(\log n)^{-(q-1)}$ and $\frac{t_n-1}{\log n}\to1$. This proves~\eqref{eq:app-overlap-limit}.

For spacings of order $q-1$,~\eqref{eq:app-threshold} and~\eqref{eq:gamma-tail} give
\[
\begin{aligned}
nQ_{q-1}(t_n-1)
\sim\frac{ne^{-(t_n-1)}(t_n-1)^{q-2}}{(q-2)!} 
\sim\frac{(q-1)e^{1-d}}{\log n}\to0.
\end{aligned}
\]
The joint spacing representation gives the first equality below. Splitting at $rT_n=t_n-1$ and applying the union bound to all starts gives
\[
\begin{aligned}
&\Pr\{M_n^{(q-1)}>r\}\\
=&\,\Pr\!\left\{\max_{1\leq i\leq n}Y_i^{(q-1)}>rT_n\right\}\\
\leq&\,\Pr\{rT_n<t_n-1\}+\sum_{i=1}^n\Pr\{Y_i^{(q-1)}>t_n-1\}\\
=&\,\Pr\{rT_n<t_n-1\}+nQ_{q-1}(t_n-1)\to0.
\end{aligned}
\]
\end{proof}
}

{
\begin{assertion}\label{app:assert-arc}
Fix a subarc $\mathcal S$ of positive length on the unit circle. Let $Z_n^{(q+1)}(r,\mathcal S)$ denote the number of circular spacings of order $q+1$ that lie wholly in $\mathcal S$ and have length greater than $r$. As $n\to\infty$,
\[
Z_n^{(q+1)}(r,\mathcal S)\xrightarrow{p}\infty.
\]
\end{assertion}

\begin{proof}
Measure arc length from the initial endpoint of $\mathcal S$ in the direction of the arc. With the sample parameters in increasing order, $\tau_j$ is the location of the $j$th point and $\frac{j}{n}$ its normalized rank. For a uniform sample on $[0,1)$, the order statistics satisfy
\[
\max_{1\leq j\leq n}\left|\tau_j-\frac{j}{n}\right|\xrightarrow{p}0.
\]
This lets us select deterministic indices and control the locations of the resulting spacings.

Fix $0<a'<b'<|\mathcal S|$ and select the indices $j$ with $a'\leq \frac{j}{n}\leq b'$. The uniform bound above controls the difference between the deterministic rank fraction $\frac{j}{n}$ and the random left endpoint $\tau_j$ simultaneously for all selected indices. By~\eqref{eq:app-interval-spacing-representation}, $(\frac{V_j}{T_{n+1}})_{j=0}^n$ has the joint law of the original spacing vector. Construct the spacings from these normalized variables and continue to write $\tau_j$ for the sum of the first $j$ spacings. Arrange the selected $V_j$ in index order and take successive groups of $q+1$, discarding any incomplete final group. There are $n(b'-a')+O(1)$ indices, giving $\Theta(n)$ disjoint groups.

The group $V_i,\ldots,V_{i+q}$ corresponds to the spacing from $\tau_i$ to $\tau_{i+q+1}$. Its normalized endpoint indices are at least $a'$ and at most $b'+\frac{1}{n}$, since $i\geq na'$ and $i+q\leq nb'$. Both stay a fixed positive distance from the arc boundaries for all sufficiently large $n$. By uniform convergence, all selected spacings then lie wholly in $\mathcal S$ with probability tending to one.

The groups use disjoint independent variables, so their sums are independent and have distribution $\mathrm{Gamma}(q+1,1)$. Let $K_n$ count the groups whose sum exceeds $t_n+1$. By~\eqref{eq:app-threshold} and~\eqref{eq:gamma-tail}, the exceedance probability for each group satisfies
\[
Q_{q+1}(t_n+1) \sim\frac{e^{-(t_n+1)}(t_n+1)^q}{q!} \sim\frac{e^{-d-1}}{q}\frac{\log n}{n}.
\]
Multiplying by the number of groups gives
\[
\nu_n:=\mathbb E[K_n]=\Theta(n)\,Q_{q+1}(t_n+1)=\Theta(\log n).
\]
As a sum of independent indicators, $K_n$ has variance at most $\nu_n$. Chebyshev's inequality~\cite{blitzstein2019introduction} gives
\[
\Pr\{K_n<\frac{\nu_n}{2}\}
\leq\frac{4\mathrm{Var}(K_n)}{\nu_n^2}\leq\frac{4}{\nu_n}\to0.
\]
Since $\nu_n\to\infty$, we obtain $K_n\xrightarrow{p}\infty$.

By~\eqref{eq:app-interval-normalization}, $rT_{n+1}\leq t_n+1$ with probability tending to one. On that event, each group counted by $K_n$ gives a spacing of length
\[
\tau_{i+q+1}-\tau_i
=\frac{\sum_{j=0}^qV_{i+j}}{T_{n+1}}
>\frac{t_n+1}{T_{n+1}}\geq r.
\]
Distinct starting indices give distinct spacings. When both the location and length bounds hold, the constructed sample therefore has at least $K_n$ long spacings in $\mathcal S$. These bounds hold jointly with probability tending to one. Since the constructed spacing vector has the law of the original one, for each fixed positive integer $M$,
\[
\Pr\{Z_n^{(q+1)}(r,\mathcal S)<M\}
\leq\Pr\{K_n<M\}+o(1)\to0.
\]
Thus $Z_n^{(q+1)}(r,\mathcal S)\xrightarrow{p}\infty$.
\end{proof}
}

The three assertions prove the lemma for fixed $d$. Now let $d_n\to d$ be deterministic and set $r=a_{n,q}(d_n)$. We still have $t_n=nr\sim\log n$, and the factor $e^{-d_n}$ in the tail estimates tends to $e^{-d}$. The same factorial moment estimates and threshold comparisons therefore give all three assertions for this choice of $r$, completing the proof.

\end{document}